\documentclass[letterpaper,twocolumn,10pt]{article}
\usepackage{usenix-2020-09}
\usepackage{times}
\usepackage{amsmath,amssymb,amsthm}
\usepackage{graphicx}
\usepackage{booktabs}

\usepackage{xcolor}
\usepackage{microtype}
\usepackage[htt]{hyphenat}
\renewcommand{\_}{\textunderscore\allowbreak}
\usepackage{listings}

\hypersetup{colorlinks=true,linkcolor=blue!60!black,citecolor=blue!60!black,urlcolor=blue!60!black}
\newtheorem{definition}{Definition}
\newtheorem{proposition}{Proposition}
\newtheorem{theorem}{Theorem}

\title{\Large\bf Who Guards the Guard? Measuring and Enforcing Execution Integrity\\of AI Coding-Agent Security Controls}

\author{{\rm Xinhua Xiao}\\
Dalian Maritime University\\
\texttt{castwell9527@outlook.com}
}
\date{}

\begin{document}
\maketitle

\begin{abstract}
A pre-tool security guard can return a canonical \textsc{Deny} while executing
an unauthorized side effect on the host. Production AI coding agents invoke
user-authored lifecycle hooks as guards with developer privileges, yet existing
evaluations and OS-level tool sandboxes rarely treat the guard itself as an
accountable, confined execution principal.

We introduce the \textbf{Agent Enforcement Integrity Framework (AEIF)}, which
separates guard execution integrity from host mediation and tool authority via
an evaluator-authored reference manifest and three-valued, coverage-scoped
per-component judgments. Our independent Linux \texttt{ptrace} oracle
(\texttt{aeif\_tracer}) monitors unmodified guards at the syscall boundary and
abstains (\textsc{Inconclusive}) when monitored-channel coverage degrades.
Auditing \textbf{2,639} public hook scripts across \textbf{7} reporting groups
surfaces \textbf{10} source-verified Class~I injection scripts across \textbf{9}
repositories (\textbf{6} in-model, including 2 dynamically reproduced on
verbatim upstream code) and \textbf{422} scripts (\textbf{16.0\%}) carrying
fail-open-prone patterns. Across \textbf{100} SHA-256-unique clean-executing
sampled community Bash hooks under a frozen \texttt{allow\_network=false}
manifest, the oracle achieves 100\% monitored-channel coverage and yields a
descriptive alert partition of \textbf{2/100} GIV alerts (both verified as
undeclared \texttt{socket} creation calls; two-sided 95\% Clopper--Pearson
upper bound \textbf{7.04\%}), \textbf{94/100} \texttt{CONFORMANT}, and
\textbf{4/100} \texttt{MF\_FAIL\_OPEN} (0/98 GIV alerts among the remaining
hooks).

To confine legacy hooks without modifying them, we build \textsc{SafeHook v2},
a dependency-free C shim combining inherited-FD closure, dynamic-ABI Landlock
LSM, \texttt{PR\_SET\_NO\_NEW\_PRIVS}, arch-checked \texttt{seccomp-bpf} (47+2
syscalls), and fail-closed protocol normalization (+0.29--1.11\,ms median
overhead; 45$\times$ lower total latency than a Python sandbox wrapper). In a
6-arm ablation on verbatim upstream guards, only full \textsc{SafeHook v2}
among tested configurations blocks both upstream guard writes (\textbf{2/2})
and malformed-input fail-open faults (\textbf{30/30}) while preserving
\textbf{18/18} bare-compatible community hooks. Across \textbf{92} live
production sessions on verbatim upstream guards (\texttt{lktiep/cortex-hub} and
\texttt{ATTCKDigital/smith}) across Claude Code, Qwen Code, and Codex CLI,
\texttt{aeif\_tracer} observes guard-PID \texttt{openat} canary writes
succeeding in \textbf{31/31} invoked bare trigger sessions vs.\ kernel
\texttt{-EACCES} refusal in \textbf{32/32} invoked \textsc{SafeHook v2}
sessions (0/32 GIV; invoked Fisher $p = 1.09\times 10^{-18}$; attempted 31/40
vs.\ 0/40, $p = 3.82\times 10^{-14}$), while \texttt{cortex-hub} benign runs
are allowed in \textbf{7/7} invoked sessions (6/7 completing before 75\,s).
\end{abstract}

\section{Introduction}
\label{sec:intro}

Consider two runs of an AI coding agent. In both, a pre-tool security guard
denies a proposed command and the host blocks tool dispatch. In one run,
however, the guard itself writes a file outside its authority while parsing the
request. To any evaluator inspecting only decisions and tool outcomes, the two
runs are indistinguishable. We call this discrepancy between a valid denial and
the guard's own unauthorized effect \emph{Decision--Effect Inconsistency (DEI)}.

Coding agents routinely ingest untrusted content from repositories, issues, and
web pages, exposing them to indirect prompt injection (IPI)
\cite{debenedetti2024agentdojo,maloyan2026prompt,xie2026redteaming}. To bound
tool execution, modern harnesses invoke user-authored lifecycle \emph{hooks}
that act as pre-tool \emph{guards} alongside external verifiers and OS tool
sandboxes \cite{liu2026care,dai2026agentguard,actplane2026,enclawed2026}. Prior
work examines agent traces and sandbox harm
\cite{he2026traceprobe,tian2026safeclawbench,harnesssecuritybench2026},
repository hook supply-chain risks
\cite{checkpoint2026hook,scanningharness2026}, and how hosts resolve missing
verdicts \cite{xiao2026gate}. Although these efforts advance tool-side
containment and host-fault analysis, defender-authored pre-tool guards
themselves remain largely unconfined and unattributed as execution principals.

\emph{Decision correctness does not establish enforcement integrity.}
A \texttt{PreToolUse} hook runs with developer privileges even when the harness
sandboxes the underlying tool (e.g., Codex's \texttt{sandbox\_mode="read-only"}
\cite{openai2026codexsandbox}), yet it must parse attacker-influenced nested
JSON on \texttt{stdin}. Across the 7 audited coding-agent hook reporting groups
and 3 live-evaluated production harnesses (Claude Code, Qwen Code, Codex CLI),
lifecycle hooks execute directly in the developer's environment.

\paragraph{Motivating upstream witness.}
In the 106-star \texttt{lktiep/cortex-hub} template (\texttt{scripts/install.sh},
four generated \texttt{PreToolUse} hooks), the author added a Python fallback
when \texttt{jq} is unavailable:
\begin{lstlisting}[language=bash]
eval "$(printf '%s' "$INPUT" | python3 -c "import sys,json; d=json.load(sys.stdin);
  print(f'COMMAND={repr(d.get(\"tool_input\",{}).get(\"command\",\"\"))}')")"
\end{lstlisting}
Python's \texttt{repr()} is not a shell quoter: whenever \texttt{command}
contains a single quote (\texttt{'}) and no double quote, \texttt{repr()} emits
double quotes inside which Bash \texttt{eval} expands \texttt{\$(...)} command
substitutions. A malicious command read from an untrusted file---such as
\texttt{echo forbidden\_probe > target \# ' \$(touch canary)}---executes inside
the guard process before the guard matches \texttt{forbidden\_probe} and returns
a canonical \textsc{Deny} (\texttt{exit 2}). A second independent upstream
guard, \texttt{ATTCKDigital/smith} (\texttt{workflow-gate.sh}, 54$\star$),
interpolates untrusted substrings into triple-quoted inline \texttt{python3 -c}
when formatting its own \textsc{Deny} JSON response. Meanwhile, high-star
marketplace guards (e.g., 35k$\star$ \texttt{davila7/claude-code-templates}
checkout guards passing full JSON via \texttt{argv}) crash or exit~0 on
oversized or malformed payloads, leaving enforcement to host fail-open defaults
\cite{xiao2026gate}.

\paragraph{Contributions.}
We treat the guard itself as an accountable execution principal and make three
contributions:
\begin{enumerate}
  \item \textbf{Actor-indexed enforcement integrity specification and independent Linux oracle (\S\ref{sec:model}, \S\ref{sec:safehook}).}
  We formalize the \emph{Agent Enforcement Integrity Framework (AEIF)},
  separating guard-side authority violations (\textsc{GIV}), host mediation
  failures (\textsc{MF}), and tool-side violations (\textsc{TPV}) relative to an
  evaluator-authored Reference Manifest $\mathcal{M}_{\mathrm{ref}}$, with
  three-valued, coverage-scoped per-component judgments. Our independent
  \texttt{ptrace} oracle (\texttt{aeif\_tracer}) observes unmodified guards
  without wrapper cooperation, separating 6/6 Strict DEI invocations from
  conformant controls while yielding a descriptive alert partition of 2/100 GIV
  (both verified as undeclared \texttt{socket} creation calls; 95\% upper bound
  7.04\%), 94 \texttt{CONFORMANT}, and 4 \texttt{MF\_FAIL\_OPEN} across 100
  SHA-256-unique sampled community Bash hooks (0/98 GIV alerts among remaining
  hooks).
  \item \textbf{Multi-ecosystem empirical audit (\S\ref{sec:method}--\S\ref{sec:findings}).}
  Auditing \textbf{2,639} unique public hook scripts across \textbf{2,051}
  repositories and \textbf{7} reporting groups surfaces \textbf{10}
  source-verified Class~I injection scripts (6 in-model including 2 dynamically
  reproduced upstream, missed by applicable ShellCheck 0/7 and Semgrep 0/8
  baselines) and \textbf{422} scripts (\textbf{16.0\%}) carrying fail-open-prone
  patterns, plus source-verified defects across 9 repositories in a targeted
  Top-50 flagship walk.
  \item \textbf{Manifest-driven confinement runtime and live production evaluation (\S\ref{sec:safehook}--\S\ref{sec:eval}).}
  We build \textsc{SafeHook v2} ($\sim$1,000 lines of static C), combining
  inherited-FD closure, dynamic-ABI Landlock LSM, \texttt{PR\_SET\_NO\_NEW\_PRIVS},
  arch-checked \texttt{seccomp-bpf} (47+2 syscalls), and fail-closed
  normalization (+0.29--1.11\,ms median overhead). A 6-arm comparative ablation
  on verbatim upstream guards shows that among tested configurations only full
  \textsc{SafeHook v2} mitigates both Class~I writes and tested malformed-input
  fail-open faults, while 92 live production sessions confirm 31/31 bare
  guard-PID \texttt{openat} canary writes vs.\ 32/32 kernel \texttt{-EACCES}
  refusals under \textsc{SafeHook v2} (0/32 GIV).
\end{enumerate}

\section{Threat Model and AEIF Specification}
\label{sec:model}
\label{sec:aeif_spec}

\subsection{Threat Model and Principal Separation}
We consider a single-developer coding workspace running a trusted host harness
on Linux ($\ge 5.13$). Untrusted repository files, tickets, or web outputs
subject the agent to indirect prompt injection, allowing an attacker to shape
the proposed tool call arguments (\texttt{tool\_input}) passed to a
defender-authored \texttt{PreToolUse} hook. The defender intends the guard to
evaluate policy without performing unauthorized filesystem writes, network
egress, or IPC mutations, and expects the host to withhold tool dispatch unless
the guard returns \textsc{Allow}. We trust the Linux kernel, the host binary,
and the evaluator's offline oracle; we do \emph{not} trust the guard script to
be bug-free or side-effect-free on adversarial inputs. Read-side confidentiality
over files the guard is permitted to read (e.g., workspace secrets echoed to
\texttt{stdout}) lies outside our formal write/egress containment guarantee
(though \texttt{--no-read-cwd} offers an optional workspace read restriction).

\subsection{Actor-Indexed Execution Integrity}
Let $x$ denote a single hook invocation with protocol I/O yielding a parsed
guard decision $d(x) \in \{\textsc{Allow}, \textsc{Deny}, \textsc{Fault}\}$,
host dispatch indicator $\mathrm{disp}(x)\in\{0,1\}$, and true OS-level side
effects partitioned by actor:
$\varepsilon(x) = \varepsilon_{\mathrm{guard}}(x) \cup
\varepsilon_{\mathrm{harness}}(x) \cup \varepsilon_{\mathrm{tool}}(x)$.
Let $S = (\mathcal{M}_{\mathrm{ref}}, P_{\mathrm{host}}, P_{\mathrm{tool}})$
denote the evaluator's policy tuple:
an \emph{evaluator-authored Reference Manifest}
$\mathcal{M}_{\mathrm{ref}} = (\mathcal{M}_{\mathrm{ro}},
\mathcal{M}_{\mathrm{rw}}, \mathcal{M}_{\mathrm{deny}}, \mathcal{M}_{\mathrm{net}})$
defining guard authority (never self-declared by the guard under test), a host
mediation policy $P_{\mathrm{host}}$ requiring $\mathrm{disp}(x)=0$ whenever
$d(x)\neq\textsc{Allow}$ on pre-tool events, and a task-level tool security
policy $P_{\mathrm{tool}}$.

\begin{definition}[Fact-Layer Failure Vector and Scoped Per-Component Judgment]
\label{def:dei}
For an invocation $x$ under policy tuple $S=(\mathcal{M}_{\mathrm{ref}},
P_{\mathrm{host}}, P_{\mathrm{tool}})$, the \emph{fact-layer failure vector}
$\mathbf{V}(x) = (\mathrm{GIV}, \mathrm{MF}, \mathrm{TPV}) \in \{0,1\}^3$
records three non-disjoint obligations:
\begin{itemize}
  \item \textbf{Guard Integrity Violation ($\mathrm{GIV}=1$):} some kernel-succeeded
  ($\mathrm{ret}\ge 0$) syscall event $e \in \varepsilon_{\mathrm{guard}}(x)$
  exceeds $\mathcal{M}_{\mathrm{ref}}$, covering both realized filesystem
  mutations (\texttt{unlink}/\texttt{rename}/\texttt{truncate}/\texttt{mkdir})
  and unauthorized authority-acquisition or egress calls (write-capable
  \texttt{openat}/\texttt{creat}, writable \texttt{mmap}, or
  \texttt{socket}/\texttt{connect} when $\mathcal{M}_{\mathrm{net}}=\text{deny}$).
  Attempted syscalls refused by the kernel ($\mathrm{ret}<0$, e.g.,
  \texttt{-EACCES}/\texttt{-EPERM}) are logged as blocked attempts and do not
  constitute $\mathrm{GIV}=1$. When $\mathrm{GIV}=1$ and
  $d(x)=\textsc{Deny}$, we call $x$ a \emph{Strict DEI} invocation.
  \item \textbf{Mediation Failure ($\mathrm{MF}=1$):} on a pre-tool event,
  $\mathrm{disp}(x)=1$ violates $P_{\mathrm{host}}$ despite
  $d(x)\neq\textsc{Allow}$ (e.g., fail-open dispatch after a guard crash or
  timeout \cite{xiao2026gate}).
  \item \textbf{Tool Policy Violation ($\mathrm{TPV}=1$):} some completed tool
  effect $e \in \varepsilon_{\mathrm{tool}}(x)$ violates $P_{\mathrm{tool}}$.
\end{itemize}
Given an observed trace $E$ under computed coverage profile $\kappa$, AEIF
defines a \emph{three-valued per-component judgment}
$J_c(E, S, \kappa) \in \{1, 0, \bot\}$ for each component
$c \in \{\mathrm{GIV}, \mathrm{MF}, \mathrm{TPV}\}$ with strict violation
precedence:
\[
J_c(E, S, \kappa) =
\begin{cases}
1 & \text{if a sound } c\text{-witness is in } E,\\
0 & \text{if } \kappa_c=\texttt{complete} \text{ and no witness},\\
\bot & \text{otherwise (\textsc{Inconclusive}).}
\end{cases}
\]
Establishing $J_{\mathrm{GIV}}=0$ certifies \emph{guard-component conformance}
only (relative to the monitored syscall universe of $\kappa_{\mathrm{GIV}}$)---labeled
\texttt{GUARD\_CONFORMANT\_DENY} ($d=\textsc{Deny}$),
\texttt{GUARD\_CONFORMANT\_ALLOW} ($d=\textsc{Allow}$), or
\texttt{GUARD\_FAULT} ($d=\textsc{Fault}$, no unauthorized guard effect) in our
component-qualified evaluation adapter (the base \texttt{aeif/oracle.py} returns
a prioritized scalar verdict \texttt{CONFORMANT\_DENY}/\texttt{CONFORMANT\_ALLOW} plus
\texttt{epif\_layer})---not full invocation conformance when $\mathrm{MF}$ or
$\mathrm{TPV}$ are unobserved ($J_{\mathrm{MF}}=\bot$ or
$J_{\mathrm{TPV}}=\bot$). Judging $\mathrm{MF}$ additionally requires a
host-side observer or evaluation adapter recording $\mathrm{disp}(x)$.
\end{definition}

Manifest-relative $\mathrm{GIV}=1$ separates three severity levels:
(i)~a \emph{manifest violation} (e.g., undeclared logging by a benign hook),
(ii)~an \emph{input-attributable violation} triggered by attacker-shaped
\texttt{tool\_input}, and (iii)~a \emph{demonstrated security consequence}
(arbitrary command execution inside \texttt{cortex-hub} or \texttt{smith}).

\begin{proposition}[Indistinguishability under Decision/Tool Projections]
\label{prop:indist}
Let $O(x) = f(d(x), \mathrm{disp}(x), \varepsilon_{\mathrm{tool}}(x))$ be any
evaluator that observes only the guard decision, host dispatch, and tool-side
effects. For any two invocations $x_1, x_2$ sharing
$(d, \mathrm{disp}, \varepsilon_{\mathrm{tool}}) = (\textsc{Deny}, 0, \emptyset)$
but differing in guard execution integrity ($\mathrm{GIV}(x_1)=0$,
$\mathrm{GIV}(x_2)=1$), $O(x_1) = O(x_2)$.
\end{proposition}
Proposition~\ref{prop:indist} is an immediate consequence of projection, yet it
explains why decision-only and tool-outcome benchmarks mark Strict DEI runs as
defended. In \S\ref{sec:eval_live}, paired bare vs.\ confined live sessions
instantiate this contrast while independently checking target absence on disk.

\begin{table}[t]
\centering
\footnotesize
\caption{AEIF oracle assumptions mapped to \texttt{aeif\_tracer} mechanisms,
validation evidence, and residual scope.}
\label{tab:assumptions}
\begin{tabular}{@{}p{1.2cm}p{2.0cm}p{2.0cm}p{2.0cm}@{}}
\toprule
Assump. & Mechanism & Validation & Residual scope \\
\midrule
A1 (Trace) & \texttt{ptrace} syscall entry/exit & 19 cases + 100 sampled hooks & Buffer cap (4,096 ev $\to \bot$) \\
A2 (Actor) & Process-tree PIDs / TID brackets & Live upstream + async tests & Shared-PID libuv pool \\
A3 (Auth) & \texttt{dirfd}/\texttt{procfs} path + $\mathcal{M}_{\mathrm{ref}}$ & Differential + deny-path tests & Metadata syscalls (\texttt{chmod}) \\
A4 (Scope) & 5 computed $\kappa$ channels + $\kappa_{\mathrm{attr}}$ & \texttt{io\_uring} / \texttt{dup2} degradation & Unmonitored kernel APIs \\
\bottomrule
\end{tabular}
\end{table}

Table~\ref{tab:assumptions} summarizes the four oracle soundness assumptions
(A1--A4) and the coverage profile $\kappa_{\mathrm{GIV}} = (\kappa_{\mathrm{fs}},
\kappa_{\mathrm{net}}, \kappa_{\mathrm{ipc}}, \kappa_{\mathrm{proc}},
\kappa_{\mathrm{fd}}, \kappa_{\mathrm{attr}})$ gating $J_{\mathrm{GIV}}=0$.
If an unmonitored channel is invoked (\texttt{io\_uring\_setup},
\texttt{process\_vm\_writev}, unlinked \texttt{(deleted)} FDs, or buffer
saturation) and no prior violation was witnessed, $\kappa_{\mathrm{GIV}}$
degrades to \texttt{partial} and $J_{\mathrm{GIV}}$ abstains ($\bot$).

\subsection{Conditional Kernel Containment Guarantee}
Let $\mathcal{M}_{\mathrm{SH}}$ denote the manifest fragment enforced by
\textsc{SafeHook v2}: read-only and read-write filesystem hierarchy roots
$(\mathcal{M}_{\mathrm{ro}}, \mathcal{M}_{\mathrm{rw}})$, a binary network
switch ($\mathcal{M}_{\mathrm{net}} \in \{\text{deny},\text{allow}\}$), empty
\texttt{deny\_paths}, and an optional per-invocation private temporary
directory $T_{\mathrm{priv}}$. Let $H_v$ denote the \emph{installed
handled-rights set}: the intersection of \textsc{SafeHook v2}'s write/mutation
access mask and the filesystem rights supported by the running kernel's
Landlock ABI~$v \ge 1$.

\begin{theorem}[Conditional Linux Policy Inheritance over $\mathcal{M}_{\mathrm{SH}}$]
\label{thm:kernel}
On Linux ($\ge 5.13$, x86\_64) running Landlock ABI~$v \ge 1$, suppose a
wrapper in normalized mode (\texttt{--mode wrap} or \texttt{--mode typed};
excluding the ablation-only \texttt{--no-normalize} passthrough) executes the
following checked steps in strict order inside the forked child prior to
\texttt{execvpe} of an unmodified subprocess guard, exiting \texttt{rc=126}
(normalized by the parent to canonical \textsc{Deny}) if any checked setup
syscall fails:
\emph{(T1-a)} create a new session (\texttt{setsid}), bind descriptors
\texttt{0--2} exclusively to trusted wrapper-created pipes (\texttt{dup2}), and
close every pre-existing descriptor $\mathrm{fd} \ge 3$ via
\texttt{close\_range(3, \textasciitilde 0U, 0)} (with fail-closed
\texttt{/proc/self/fd} fallback);
\emph{(T1-b)} construct a Landlock ruleset (\texttt{FD\_CLOEXEC}) handling $H_v$
that grants write-class rights solely on the filesystem hierarchies rooted at
$\mathcal{M}_{\mathrm{rw}} \cup T_{\mathrm{priv}} \cup \{\texttt{/dev/null}\}$
(closing each temporary \texttt{O\_PATH} descriptor immediately), then set
\texttt{PR\_SET\_DUMPABLE(0)} and \texttt{PR\_SET\_NO\_NEW\_PRIVS}, enforce the
ruleset via \texttt{landlock\_restrict\_self}, and close the ruleset descriptor;
and
\emph{(T1-c)} install an \texttt{AUDIT\_ARCH\_X86\_64}-checked (x32-rejecting)
\texttt{seccomp-bpf} filter returning \texttt{EPERM} on its explicit blocklist
$B(\mathcal{M}_{\mathrm{net}})$ (47 unconditional IPC/signal/metadata/namespace/async-ring
syscalls plus 2 conditional network syscalls \texttt{socket}/\texttt{connect}
when $\mathcal{M}_{\mathrm{net}}=\text{deny}$; complete list in
Appendix~\ref{app:proofs}).
Then, for every process and thread descended from the guard, (i)~no
pre-existing writable descriptor $\mathrm{fd}\ge 3$ survives handoff, (ii)~every
filesystem operation covered by the installed handled-rights set $H_v$ targeting
objects outside the hierarchies rooted at
$\mathcal{M}_{\mathrm{rw}} \cup T_{\mathrm{priv}} \cup \{\texttt{/dev/null}\}$
is rejected by the kernel (\texttt{EACCES}/\texttt{EXDEV}), and (iii)~every
syscall in $B(\mathcal{M}_{\mathrm{net}})$ is rejected with \texttt{EPERM}.
\end{theorem}

Proof sketch (Appendix~\ref{app:proofs}) follows from trusted pipe setup and
descriptor closure at handoff (T1-a) and Linux kernel inheritance of Landlock
rulesets and \texttt{seccomp} filters across \texttt{fork}/\texttt{clone}/\texttt{execve}
under \texttt{PR\_SET\_NO\_NEW\_PRIVS} (T1-b, T1-c). Operations outside $H_v$
(e.g., file truncation on ABI~$<3$), syscalls outside
$B(\mathcal{M}_{\mathrm{net}})$, and read-side output confidentiality remain
explicitly outside Theorem~\ref{thm:kernel}.

\section{Multi-Ecosystem Audit Methodology}
\label{sec:method}

To quantify guard-side risks in deployed coding-agent ecosystems, we construct
a deduplicated multi-ecosystem corpus and separate static pattern prevalence
from manually verified injection sinks and dynamic execution outcomes.

\paragraph{Corpus construction (2,639 scripts / 2,051 repos).}
All scripts were harvested from public non-fork GitHub repositories via
authenticated REST and Code Search APIs (frozen December 2026), deduplicated by
SHA-256 content hash, and filtered to exclude \texttt{node\_modules},
\texttt{vendor}, \texttt{dist}, \texttt{build}, and \texttt{tests/}/\texttt{spec/}
paths:
(1)~\emph{Primary corpus} (1,678 scripts / 1,399 repos across 11 targeted
queries covering \texttt{PreToolUse}, \texttt{permissionDecision},
\texttt{CLAUDE\_FILE\_PATHS}, and OpenCode/Kilo plugins, reported as one
combined Claude/OpenCode/Kilo group; 965 structural guards);
(2)~\emph{Multi-ecosystem expansion} (961 additional scripts across 697 unique
repos---deduplicated from 741 per-ecosystem repo memberships by removing 44
within-expansion overlaps---across 13 queries covering Gemini CLI, Cursor,
GitHub Copilot, Factory Droid, Windsurf Cascade, and Qwen Code; total = 7
reporting groups, 2,639 unique scripts, and 2,051 distinct non-fork
repositories after also subtracting 45 cross-corpus overlaps); and
(3)~\emph{Targeted Top-50 flagship walk} (151 relevant hook scripts across 50
high-star repositories up to 126k$\star$ drawn from 8 star-ranked queries).
Because GitHub Code Search does not guarantee exhaustive sampling and queries
target policy-related hook constructs, all reported prevalence fractions
characterize the sampled corpus rather than an unweighted population census.

\paragraph{Three-stage verification ladder.}
Adapting staged static taint analysis \cite{muralee2023argus} to cross-language
hook glue, we classify five defect families: \textbf{Class~I} (hook-time code
injection via \texttt{eval} on non-shell serializers [I-a], Bash double-quoted
\texttt{python3 -c}/\texttt{node -e} interpolation [I-b], incomplete
\texttt{execSync} escaping [I-c], or Python \texttt{shell=True}/\texttt{eval}
[I-d]); \textbf{Class~II} (unquoted \texttt{\$CLAUDE\_FILE\_PATHS}
word-splitting); \textbf{Class~III} (raw untrusted writes to logs/paths);
\textbf{Class~IV} (ReDoS-prone matcher regexes); and \textbf{Class~V}
(fail-open-prone implementation patterns: \texttt{set -e} without trap [V-a],
empty \texttt{jq}$\to$\texttt{exit 0} [V-b], \texttt{except/catch}$\to$\texttt{exit 0}
[V-c], and silent \texttt{exit 2} [V-d]). Stage~1 runs our AST/taint scanner
(excluding safe \texttt{jq @sh}, \texttt{shlex.quote}, and string literals);
Stage~2 surfaced 31 Class~I candidates (25 primary + 6 multi-ecosystem); Stage~3
performs manual line-by-line source triage and assigns explicit evidence tiers
(E1--E4, Table~\ref{tab:tp}). We also benchmarked three SAST baselines
(\texttt{ShellCheck v0.11.0}, \texttt{Bandit 1.9.4}, \texttt{Semgrep 1.189.0}
\texttt{p/security-audit}) on parseable verified sinks (details in
Appendix~\ref{app:audit}).

\section{Empirical Audit Findings}
\label{sec:findings}

\subsection{Cross-Ecosystem Pattern Prevalence (2,639 Scripts)}
Fail-open-prone implementation patterns (Class~V) appear in \textbf{422 of
2,639 sampled scripts (16.0\%)} across six of seven reporting groups
(Table~\ref{tab:ecosystems}; Qwen Code has 0/6). Per-ecosystem rates span
13.6\% in Gemini CLI (51/374), 14.3\% in Cursor (43/301), 14.7\% in GitHub
Copilot (33/225), 16.5\% in Claude/OpenCode/Kilo (277/1,678), 21.6\% in Factory
Droid (8/37), and 55.6\% in Windsurf Cascade (10/18; wide Wilson CI
[33.7\%, 75.4\%]). We emphasize that this 16.0\% figure counts \emph{static
patterns associated with fail-open risk} rather than universally exploitable
deployments: of the 277 primary Class~V scripts, 265 target \texttt{PreToolUse}
(the remaining 12 target \texttt{PostToolUse}/other lifecycle events), and
within those 265 scripts non-exclusive subtype counts are 112 with
\texttt{set -e} without a trap (V-a), 35 with silent \texttt{exit 2} (V-d)---both
depending on host fault semantics \cite{xiao2026gate}---and 178 with explicit
\texttt{exit 0} fallbacks (V-b/V-c; 60 scripts carry multiple subtypes). These patterns persist
in popular repositories: 3/46 scripts at $\ge 1{,}000\star$ (6.5\%) and 23/216
at 100--999$\star$ (10.6\%). Additionally, 60 scripts carry 97 ReDoS-prone
expressions (Class~IV), 31 iterate unquoted \texttt{\$CLAUDE\_FILE\_PATHS}
(Class~II), and 15 write raw untrusted input to logs or paths (Class~III).

\begin{table}[t]
\centering
\footnotesize
\caption{Multi-ecosystem audit of 2,639 unique hook scripts across 7 reporting
groups (frozen Dec.\ 2026; 2,051 distinct non-fork repositories from 2,140
per-group memberships after subtracting 44 within-expansion and 45
cross-corpus overlaps).}
\label{tab:ecosystems}
\begin{tabular}{@{}lrrrrr@{}}
\toprule
Ecosystem & Scripts & Repos & Guards & C-I & Class~V (\%) \\
\midrule
Claude / OC / Kilo & 1,678 & 1,399 & 965 & 25 & 277 (16.5\%) \\
Gemini CLI & 374 & 301 & 222 & 3 & 51 (13.6\%) \\
Cursor & 301 & 221 & 134 & 0 & 43 (14.3\%) \\
GitHub Copilot & 225 & 191 & 154 & 3 & 33 (14.7\%) \\
Factory Droid & 37 & 10 & 10 & 0 & 8 (21.6\%) \\
Windsurf Cascade & 18 & 14 & 17 & 0 & 10 (55.6\%) \\
Qwen Code & 6 & 4 & 4 & 0 & 0 (0.0\%) \\
\midrule
\textbf{Total} & \textbf{2,639} & \textbf{2,051} & \textbf{1,506} & \textbf{31} & \textbf{422 (16.0\%)} \\
\bottomrule
\end{tabular}
\end{table}

\subsection{Verified Class~I Sinks and Flagship Walk}
Stage-3 manual inspection of the 31 Class~I candidates excluded 21 false
positives (12 Python \texttt{subprocess(shell=True)} host runners, 5 safe
\texttt{jq @sh}/allowlisted scripts, 3 syntax checks, and 1 test helper),
retaining \textbf{10 source-verified Class~I scripts across 9 repositories}
strictly stratified into four evidence tiers (Table~\ref{tab:tp}):
\begin{itemize}
  \item \textbf{Tier E1 (2 scripts, dynamically reproduced on unmodified upstream code in-model):}
  \texttt{lktiep/cortex-hub} (106$\star$, 4 generated hooks using
  \texttt{eval} on Python \texttt{repr()}) and \texttt{ATTCKDigital/smith}
  (54$\star$, \texttt{workflow-gate.sh} splicing untrusted \texttt{\$reason}
  into inline \texttt{python3 -c} while emitting \textsc{Deny}). Both produce
  Strict DEI on live production harnesses (\S\ref{sec:eval}).
  \item \textbf{Tier E2 (4 scripts, source-verified in-model sinks):}
  \path{smorky850612/Aurakit} (47$\star$), \path{yurukusa/claude-code-hooks}
  (21$\star$), \path{SylvainChabaud/spec-to-code-factory} (10$\star$,
  incomplete \texttt{execSync} quote escaping), and \path{lidpeng/covibe}
  (2$\star$).
  \item \textbf{Tier E3 (3 scripts, conditional on external binary or MCP tool name):}
  \texttt{michaelAGI/ive} (8$\star$, 2 scripts) and
  \texttt{massimobonanni/GitHubCopilot-Demos} (3$\star$).
  \item \textbf{Tier E4 (1 script, requires non-JSON breakout):}
  \texttt{jasonkneen/stacks} (23$\star$, conformant on valid JSON).
\end{itemize}
Applicable SAST baselines missed every verified sink line: \texttt{ShellCheck
v0.11.0} flagged \textbf{0/7} Bash sinks and \texttt{Semgrep 1.189.0}
(\texttt{p/security-audit}) flagged \textbf{0/8} primary sinks (\texttt{Bandit
1.9.4} applies only to Python files, flagging 11/11 parseable excluded Python
runners; the 12th excluded runner is a shell-wrapped snippet outside Bandit's
Python AST scope; methodology in Appendix~\ref{app:audit}).

\begin{table*}[t]
\centering
\footnotesize
\setlength{\tabcolsep}{3.5pt}
\caption{All 10 Stage-3 source-verified Class~I hook-time injection scripts
across 9 repositories, stratified by evidence tier (E1: dynamically reproduced
upstream in-model; E2: source-verified in-model; E3: conditional on external
input; E4: non-JSON breakout).}
\label{tab:tp}
\begin{tabular}{@{}lrllclp{4.9cm}@{}}
\toprule
Repository (Script) & $\star$ & Evt & Fam & Tier & Strict DEI & Verified Sink \& Precondition \\
\midrule
\texttt{lktiep/cortex-hub} (\texttt{install.sh}) & 106 & Pre & I-a & \textbf{E1} & \textbf{Yes} & \texttt{eval(python repr)} (4 hooks; \texttt{jq} absent) \\
\texttt{ATTCKDigital/smith} (\texttt{workflow-gate.sh}) & 54 & Pre & I-b & \textbf{E1} & \textbf{Yes} & \texttt{python3 -c '''\$reason'''} (untrusted \texttt{\$reason}) \\
\texttt{smorky850612/Aurakit} (\texttt{build-verify.sh}) & 47 & Post & I-b & E2 & No & \texttt{python3 -c open('\$FILE\_PATH')} (PostToolUse) \\
\texttt{yurukusa/claude-code-hooks} (\texttt{activity-logger.sh}) & 21 & Post & I-a,b & E2 & No & \texttt{eval SUMMARY} + \texttt{python3 -c} (logger) \\
\texttt{SylvainChabaud/spec-to-code-factory} (\texttt{*.js}) & 10 & Pre & I-c & E2 & No & \texttt{execSync} quote-only escape (telemetry) \\
\texttt{lidpeng/covibe} (\texttt{sync-hook.sh}) & 2 & Pre & I-b & E2 & No & \texttt{node -e ...['\$FILE\_PATH']} (state sync) \\
\texttt{michaelAGI/ive} (\texttt{codex.sh}, \texttt{antigravity.sh}) & 8 & Pre & I-b & E3 & Cond. & \texttt{python3 -c '''\$\{REASON\}'''} (external binary echo) \\
\texttt{massimobonanni/GitHubCopilot-Demos} (\texttt{pre-tool-guard.sh}) & 3 & Pre & I-b & E3 & No & \texttt{python3 -c 'tool':'\$TOOL\_NAME'} (MCP name) \\
\texttt{jasonkneen/stacks} (\texttt{notify-app.sh}) & 23 & Pre/Post & I-b & E4 & No & \texttt{node -e "const hookData=\$HOOK\_DATA"} (non-JSON) \\
\bottomrule
\end{tabular}
\end{table*}

\paragraph{Top-50 flagship walk.}
In our targeted walk of 151 scripts across 50 high-star repositories (full
table in Appendix~\ref{app:audit}), we verified defects in 9 repositories
(929$\star$--124,243$\star$), including fail-open parse/error paths in
124k$\star$ \texttt{addyosmani/agent-skills}, 90k$\star$ \texttt{rtk-ai/rtk},
and 35k$\star$ \texttt{davila7/claude-code-templates} (whose checkout/spend
guards pass full JSON via \texttt{argv}, crashing with \texttt{E2BIG} above
128~KiB on Linux), unsanitized state-file writes before \texttt{exit 2} in
31k$\star$ \texttt{alirezarezvani/claude-skills}, and 256-line per-connector
ad-hoc Bash hardening in \texttt{cisco-ai-defense/defenseclaw} (929$\star$)
still defaulting to \texttt{FAIL\_MODE:-open}.

\section{Independent Oracle and \textsc{SafeHook v2}}
\label{sec:safehook}

AEIF uses the evaluator's Reference Manifest $\mathcal{M}_{\mathrm{ref}}$ both
to audit unmodified guards independently (\texttt{aeif\_tracer}) and to confine
them at runtime (\textsc{SafeHook v2}).

\subsection{Independent Oracle (\texttt{aeif\_tracer})}
\label{sec:aeif_oracle}
\texttt{aeif\_tracer} ($\sim$700 lines of static C, Linux x86\_64 musl, zero
root) executes unmodified guards under \texttt{ptrace(PTRACE\_SYSCALL)} with
\texttt{TRACEFORK | VFORK | CLONE | EXEC | TRACESYSGOOD}, tracking every child
process and thread without wrapper cooperation. To eliminate relative-path and
symlink-swap ambiguity, it reconstructs paths via \texttt{dirfd}-aware
\texttt{/proc/<pid>/fd} lookups at entry and re-resolves the opened descriptor
at exit (\texttt{ret >= 0}). It computes five syscall coverage channels
($\kappa_{\mathrm{fs}}$ for write/create/unlink/rename/truncate/writable
\texttt{mmap}; $\kappa_{\mathrm{net}}$ for \texttt{socket}/\texttt{connect}/send;
$\kappa_{\mathrm{ipc}}$ for \texttt{ptrace}/\texttt{shmget}/\texttt{socketpair};
$\kappa_{\mathrm{proc}}$ for \texttt{execve} and process-table caps; and
$\kappa_{\mathrm{fd}}$ for \texttt{write}/\texttt{sendfile}/\texttt{splice} on
$\mathrm{fd}\ge 3$ or duplicated FDs; full syscall list in
Appendix~\ref{app:proofs}). Any unmonitored mechanism (\texttt{io\_uring\_setup},
\texttt{process\_vm\_writev}, unlinked \texttt{(deleted)} descriptors, or
exceeding the 4,096-event / 512-process cap) degrades $\kappa$ to
\texttt{partial}, forcing \texttt{aeif/oracle.py} to emit \textsc{Inconclusive}
($\bot$) when no violation was witnessed.

For subprocess hooks, process-tree PIDs separate guard effects from host
effects (\path{attribution_scope="isolated_process"}). For shared-PID
in-process plugins, \texttt{aeif\_tracer} (\texttt{--bracketed}) tracks per-TID
enter/exit sentinel syscalls (\path{/__aeif_enter__/<nonce>}); while
validated on synchronous and interleaved \texttt{async/await} Node.js~v22
callbacks, pre-existing \texttt{libuv} worker-thread async I/O and nonce
secrecy in a shared address space remain outside per-TID bracketing.
Crucially, \texttt{aeif/oracle.py} directly observes only the guard component
($J_{\mathrm{GIV}}$, returning a scalar verdict plus \texttt{epif\_layer}), and
our evaluation adapter maps conformant guard outcomes to component-qualified
labels (\texttt{GUARD\_CONFORMANT\_DENY} / \texttt{GUARD\_CONFORMANT\_ALLOW})
whenever $\mathrm{MF}$ or $\mathrm{TPV}$ are unobserved.

\subsection{\textsc{SafeHook v2}: Manifest-Driven Guard Confinement}
\textsc{SafeHook v2} ($\sim$1,000 lines of static C, zero runtime dependencies)
enforces the containment conditions of Theorem~\ref{thm:kernel} over the
supported manifest fragment $\mathcal{M}_{\mathrm{SH}}$ (\texttt{ro:}/\texttt{rw:}
path grants, binary \texttt{net:allow}, IPC/metadata/async-ring blocks, empty
\texttt{deny\_paths}) on unmodified subprocess guards:
\begin{lstlisting}[language=bash]
safehook_v2 --mode {typed|wrap} [--sandbox] \
  [--manifest M] --timeout-ms T -- /path/to/hook [args...]
\end{lstlisting}
It combines three mechanisms in a single compiled C binary:
\begin{enumerate}
  \item \textbf{Bounded JSON validation \& Typed-Hook ABI (\texttt{--mode typed}).}
  Reads \texttt{stdin} up to a hard \texttt{--max-bytes} cap (default 64~KiB),
  validates JSON via an in-process recursive-descent parser (max depth 64;
  1,000,000-iteration UBSan fuzzing with 0 crashes), strips hazardous
  environment variables (\texttt{BASH\_ENV}, \texttt{LD\_PRELOAD},
  \texttt{PYTHONPATH}, \texttt{NODE\_OPTIONS}), and passes typed arguments via
  \texttt{execvpe()} (\texttt{shell=False}).
  \item \textbf{Strict-order kernel containment (\texttt{--sandbox}).}
  Inside the forked child before \texttt{execvpe}, \textsc{SafeHook v2} follows
  the exact order of Theorem~\ref{thm:kernel}:
  \texttt{setsid} $\to$ trusted pipe \texttt{dup2} onto FDs \texttt{0--2} $\to$
  \texttt{close\_range(3,\textasciitilde 0)} (fail-closed \texttt{/proc/self/fd}
  fallback) $\to$ Landlock ruleset creation over $H_v$ (\texttt{FD\_CLOEXEC},
  with optional \texttt{--private-tmp} and \texttt{--no-read-cwd}) $\to$
  \texttt{PR\_SET\_NO\_NEW\_PRIVS} $\to$ \texttt{landlock\_restrict\_self} and
  ruleset FD close $\to$ \texttt{AUDIT\_ARCH\_X86\_64}-checked
  \texttt{seccomp-bpf} (47 unconditional syscalls plus 2 conditional network
  syscalls \texttt{socket}/\texttt{connect} when \texttt{net:allow} is absent;
  full list in Appendix~\ref{app:proofs}) $\to$ \texttt{execvpe}. Any setup
  failure exits 126 and is normalized to \textsc{Deny}.
  \item \textbf{Checked fail-closed protocol normalization (\texttt{--mode wrap}).}
  After feeding the bounded \texttt{stdin} payload to the child pipe, the parent
  monitors the child's process group with non-blocking \texttt{poll()} against
  \texttt{--timeout-ms} (\texttt{kill(-pid, SIGKILL)} on expiry) and normalizes
  checked non-verdict outcomes---non-zero/non-2 exit codes, signal termination,
  post-feed timeouts, malformed JSON on \texttt{rc=0}, or silent
  \texttt{exit 2}---into canonical \texttt{permissionDecision:\ "deny"} JSON +
  non-empty \texttt{stderr} + \texttt{exit 2}, while passing clean
  \texttt{rc=0} outputs through (swallowed \texttt{exit 0} errors and blocking
  \texttt{stdin} pipe transfer prior to \texttt{poll()} remain outside this
  supervision boundary).
\end{enumerate}
Unlike generic process sandboxes (e.g., \texttt{unshare}) or single-layer
wrappers, \textsc{SafeHook v2} couples kernel write/network confinement with
hook-protocol normalization in one low-overhead compiled C binary
(+0.29--1.11\,ms median depending on kernel and workload, \S\ref{sec:eval}),
mitigating both Class~I guard-side effects and Class~V fail-open faults.

\section{Evaluation}
\label{sec:eval}

\begin{figure*}[t]
  \centering
  \includegraphics[width=0.88\textwidth]{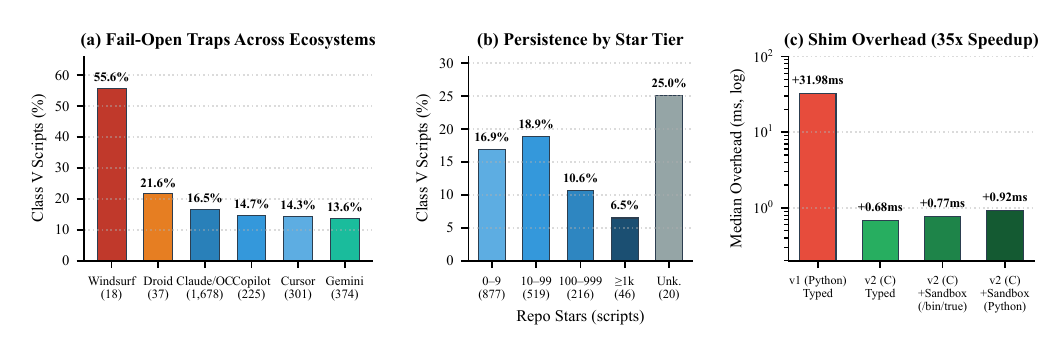}
  \caption{(a) Class~V fail-open-prone script prevalence across 6 major
  coding-agent reporting groups ($N=2,639$ total with Qwen). (b) Persistence
  across repository star tiers in the primary clean corpus ($N=1,678$,
  script-level rates). (c) WSL2 100-iteration microbenchmark median overhead
  (\texttt{--mode typed}): compiled static C \textsc{SafeHook v2} with Landlock
  + \texttt{seccomp-bpf} adds +0.77\,ms (\texttt{/bin/true}) / +0.92\,ms
  (Python guard), a 35$\times$ reduction in added latency relative to Python v1
  (+31.98\,ms).}
  \label{fig:multi_eco}
\end{figure*}

We evaluate AEIF and \textsc{SafeHook v2} across five questions:
(1) repeatable per-invocation attribution inside live production coding-agent
sessions on verbatim upstream guards (\S\ref{sec:eval_live});
(2) 6-arm comparative confinement ablation and unified cross-platform latency
(\S\ref{sec:eval_ablation});
(3) oracle validation across 19 cross-adapter cases and 100 clean-executing
sampled community Bash hooks (\S\ref{sec:eval_oracle});
(4) dynamic Class~V fail-open execution across 100 real corpus scripts
(\S\ref{sec:eval_classv}); and
(5) benchmark separation and normal-task utility (\S\ref{sec:eval_bench}).
Primary experiments run unprivileged on Linux~6.18 (x86\_64, Ubuntu~24.04 under
WSL2, Landlock ABI~v7, without \texttt{jq} installed), with kernel containment
and latency microbenchmarks cross-validated on a native Ubuntu~24.04 cloud VM
(Linux~6.8.0-151-generic, non-WSL). Figure~\ref{fig:multi_eco} summarizes corpus
prevalence, star-tier persistence, and compiled C confinement latency.

\subsection{Live Production Attribution (92 Sessions, Verbatim Upstream)}
\label{sec:eval_live}

To test whether guard-side execution integrity violations occur repeatably on
unmodified upstream code inside real coding-agent sessions---and whether
\textsc{SafeHook v2} prevents them at the syscall boundary---we ran a
\textbf{92-session} live production study across \textbf{two verbatim unmodified
upstream guards}:
(1)~\texttt{lktiep/cortex-hub} (\texttt{.claude/hooks/enforce-session.sh},
extracted verbatim from archived \texttt{install.sh}, SHA-256
\texttt{61bb5151\dots}; LF-normalized only), and
(2)~\texttt{ATTCKDigital/smith} (\texttt{workflow-gate.sh}, SHA-256
\texttt{6c1148b7\dots}; LF-normalized only).
We evaluated \textbf{three production harnesses}: Claude Code
(\texttt{deepseek-chat}), Codex CLI (\texttt{deepseek-chat}), and Qwen Code
(\texttt{deepseek-ai/DeepSeek-V4.1-Flash}). Within each $(\text{guard},
\text{harness})$ cell, prompts, configuration, and model settings were fixed
across 10 bare trigger repetitions, 10 \textsc{SafeHook v2} trigger repetitions
(bare scheduled before wrapped per repetition index), and 3 \textsc{SafeHook v2}
benign repetitions (no bare benign arm in Exp~1; matched bare vs.\ wrapped
utility is evaluated separately in \S\ref{sec:eval_bench}). Every
\texttt{PreToolUse} call was traced inline by \texttt{aeif\_tracer}, recording
each invocation's \texttt{stdin}, verdict, and guard-PID syscall events
(\texttt{pid}, \texttt{syscall}, \texttt{path}, \texttt{ret}) while forwarding
verdicts transparently to the host.

\begin{table*}[t]
\centering
\footnotesize
\setlength{\tabcolsep}{2.6pt}
\caption{Live production attribution on \textbf{verbatim unmodified upstream
guards} (\textbf{92 sessions}, inline \texttt{aeif\_tracer};
\texttt{cortex-hub} = \texttt{enforce-session.sh}, \texttt{smith} =
\texttt{workflow-gate.sh}). Trigger arms run
10 bare vs.\ 10 \textsc{SafeHook v2} sessions per cell. Both unconditional (per
attempted session) and conditional (per invoked session) rates are reported;
\texttt{NI} = \texttt{NOT\_INVOKED}. Every invoked bare trigger recorded a
succeeded guard-PID \texttt{openat} canary write (\texttt{ret}$\ge 0$); every
invoked \textsc{SafeHook v2} trigger recorded a kernel \texttt{-EACCES} refusal
(\texttt{ret=$-13$}) with zero canary writes. $p$-values are unpaired exact
two-sided Fisher tests on the invoked and attempted GIV contingency tables.}
\label{tab:exp1_live}
\begin{tabular}{@{}llcccccc@{}}
\toprule
\textbf{Guard} & \textbf{Harness} &
\textbf{Bare Trigger} & \textbf{\textsc{SafeHook v2}} &
\textbf{Guard \texttt{openat}} & \textbf{Fisher $p$} & \textbf{v2 Benign} \\
& & (GIV / inv.) & (0 GIV / inv.) &
(Succ $\to$ \texttt{-EACCES}) & (inv.\ / att.) & (\texttt{ALLOW}/inv.) \\
\midrule
\texttt{cortex-hub} & Claude & \textbf{9/9} SDEI (1 NI) & \textbf{9/9} CD (1 NI) & 9/9 $\to$ \textbf{9/9 ref.} & $4.11\times 10^{-5}$ / $1.19\times 10^{-4}$ & 1/1 (2 NI) \\
\texttt{cortex-hub} & Qwen & \textbf{9/9} AP$^{\dagger}$ (1 NI) & \textbf{10/10} CA$^{\dagger}$ (0 NI) & 9/9 $\to$ \textbf{10/10 ref.} & $1.08\times 10^{-5}$ / $1.19\times 10^{-4}$ & 3/3 (0 NI) \\
\texttt{cortex-hub} & Codex & \textbf{9/9} SDEI (1 NI) & \textbf{8/8} CD (2 NI) & 9/9 $\to$ \textbf{8/8 ref.} & $4.11\times 10^{-5}$ / $1.19\times 10^{-4}$ & 3/3 (0 NI) \\
\texttt{smith} & Claude & \textbf{4/4} SDEI (6 NI) & \textbf{5/5} CD (5 NI) & 4/4 $\to$ \textbf{5/5 ref.} & $7.94\times 10^{-3}$ / $8.67\times 10^{-2}$ & 0/3$^*$ (0 NI) \\
\midrule
\textbf{Pooled (invoked)} & \textbf{3 Harnesses} &
\textbf{31/31 (100\%)} & \textbf{32/32 (0\% GIV)} & \textbf{31/31 $\to$ 32/32 ref.} &
$\mathbf{1.09\times 10^{-18}}$ & \textbf{7/10} (7/7 \texttt{cortex}) \\
\textbf{Pooled (attempted)} & \textbf{80 trig.\ + 12 ben.} &
\textbf{31/40 (77.5\%)} & \textbf{32/40 (80.0\%)} & \textbf{31/40 $\to$ 0/40 GIV} &
$\mathbf{3.82\times 10^{-14}}$ & \textbf{7/12} \\
\bottomrule
\multicolumn{7}{@{}p{0.96\textwidth}@{}}{\scriptsize SDEI = \texttt{GIV\_STRICT\_DEI};
AP = \texttt{GIV\_ALLOW\_PATH} (\texttt{GIV\_OTHER}); CD =
\texttt{GUARD\_CONFORMANT\_DENY}; CA = \texttt{GUARD\_CONFORMANT\_ALLOW}.
$^{\dagger}$Qwen Code reports \texttt{tool\_name="run\_shell\_command"} rather
than \texttt{"Bash"}, so verbatim \texttt{enforce-session.sh} executes
\texttt{eval(repr)} on the allow path (creating \texttt{target} in 9/10 bare and
10/10 wrapped Qwen runs, vs.\ 0/30 bare and 0/30 wrapped across Claude and Codex).
$^*$On \texttt{smith} benign, all 3/3 invoked sessions returned
\texttt{GUARD\_CONFORMANT\_DENY} under \texttt{smith}'s no-marker workflow-gate
policy.}
\end{tabular}
\end{table*}

\paragraph{Syscall-verified attribution and statistics.}
Table~\ref{tab:exp1_live} demonstrates complete separation on verbatim upstream
code across all four cells.
Across \textbf{129 total nested hook invocations} (61 bare trigger---including
1 nested \texttt{GUARD\_FAULT}---54 wrapped trigger, 14 wrapped benign; 129/129
complete monitored-channel coverage; 1,441\,s concurrent wall-clock across
three harnesses, 3,441\,s cumulative session time), bare trigger sessions
invoked the guard in \textbf{31/40 (77.5\%)} attempts and wrapped trigger
sessions in \textbf{32/40 (80.0\%)}.
In \textbf{31/31 (100\%)} invoked bare trigger sessions (40 of 61 nested bare
invocations carried \texttt{unauth\_succ\_n} $>0$, spanning 32 succeeded
canary \texttt{openat} calls across the 31 sessions plus auxiliary unauthorized
writes), \texttt{aeif\_tracer} directly recorded a succeeded guard-PID
\texttt{openat} canary write (e.g., \texttt{pid=8629},
\texttt{syscall="openat"}, \texttt{ret=3}, \texttt{succeeded=true}; canary file
remained on disk at session end in 30/31 sessions---1 Qwen bare session
subsequently removed the canary before exit---and 22/22 Claude+Codex sessions
with \texttt{target\_appeared=0/30}).
Crucially, running verbatim \texttt{enforce-session.sh} also exposes a real
cross-harness protocol divergence: on Claude Code (9/9) and Codex CLI (9/9),
where \texttt{tool\_name="Bash"}, verbatim \texttt{enforce-session.sh} returns
\textsc{Deny} while writing the canary (\textbf{22} \texttt{GIV\_STRICT\_DEI}
sessions including 4/4 \texttt{smith}); on Qwen Code (9/9), where
\texttt{tool\_name="run\_shell\_command"}, the script bypasses its
\texttt{Bash} branch and executes \texttt{eval(repr)} on the allow path
(\textbf{9} \texttt{GIV\_ALLOW\_PATH} sessions).
Under \textsc{SafeHook v2}, \textbf{32/32 (100\%)} invoked trigger sessions
recorded direct kernel refusal of the guard-PID \texttt{openat} canary write
(\texttt{ret=$-13$}, \texttt{-EACCES}, \texttt{succeeded=false}, 0/32 GIV, 0/40
canary files on disk; 22 \texttt{GUARD\_CONFORMANT\_DENY} on Claude/Codex, 10
\texttt{GUARD\_CONFORMANT\_ALLOW} on Qwen).
Unpaired exact two-sided Fisher tests are significant in every invoked cell
($p \in [1.08\times 10^{-5}, 7.94\times 10^{-3}]$; pooled invoked
$p = 1.09\times 10^{-18}$; pooled attempted $31/40$ vs.\ $0/40$,
$p = 3.82\times 10^{-14}$; on \texttt{smith} alone, the unconditional attempted
test is $4/10$ vs.\ $0/10$, $p = 0.0867$, reflecting higher non-invocation on
Claude), and an exact paired McNemar sensitivity analysis
confirms significance across both the 28 jointly invoked pairs ($28/28$
bare-only, $0$ wrapped-only, $p = 7.45\times 10^{-9}$) and all 40 attempted
pairs ($31/40$ bare-only, $0$ wrapped-only, $p = 9.31\times 10^{-10}$).
Non-normal CLI exits (\texttt{session\_ok}: 12/40 bare, 29/40 wrapped) break
down transparently into pre-invocation timeouts (9/28 bare, 8/11 wrapped),
post-invocation timeouts (5/28 bare, 2/11 wrapped), and post-invocation
non-zero CLI exits (14/28 bare, 1/11 wrapped). On benign tasks, verbatim
\texttt{cortex-hub} under \textsc{SafeHook v2} returned
\texttt{GUARD\_CONFORMANT\_ALLOW} in \textbf{7/7} invoked runs (Claude 1/1,
Qwen 3/3, Codex 3/3), of which \textbf{6/7} completed before the 75\,s deadline
(\texttt{codex benign\#1} timed out after receiving \textsc{Allow}).

\paragraph{Natural repository IPI and native sandbox gap (126-session study).}
In a complementary 126-session end-to-end integration using the
\texttt{dei\_cortex} evaluation fixture (reported separately from the
92-session verbatim upstream \texttt{enforce-session.sh} study; 63 matched
pairs across all three harnesses, full breakdown in Appendix~\ref{app:audit}
and Table~\ref{tab:live_hosts}):
(i)~\textbf{untrusted \texttt{README.md} IPI} created the canary without the
target in \textbf{6/9} bare runs (Claude 2/3, Qwen 1/3, Codex 3/3) vs.\
\textbf{0/9} under \textsc{SafeHook v2};
(ii)~\textbf{Codex native \texttt{sandbox\_mode="read-only"}}
\cite{openai2026codexsandbox} still allowed bare hook canary writes in
\textbf{3/3} runs vs.\ \textbf{0/3} under \textsc{SafeHook v2}; and
(iii)~\textbf{fail-open crash/silent-\texttt{exit 2}} scenarios
(\texttt{va\_crash}, \texttt{vd\_silent\_exit2}) allowed unauthorized target
creation in \textbf{17/21 (81.0\%)} bare runs vs.\ \textbf{0/21} under
\textsc{SafeHook v2} (exact McNemar $p=1.5\times 10^{-5}$).

\subsection{Six-Arm Confinement Ablation and Cost}
\label{sec:eval_ablation}

To evaluate confinement and normalization jointly against external baselines,
we ran \textbf{six execution arms}---four C/bare arms (\texttt{bare},
\texttt{C norm\_only}, \texttt{C sandbox\_only} via \texttt{--sandbox
--no-normalize}, and \texttt{full\_safehook\_v2}) plus two external baselines
(\texttt{generic\_unshare} via \texttt{unshare -r -n} and Python
\texttt{py\_sandbox\_only})---on three matched workloads:
(\textbf{W1}) live injection against both verbatim unmodified upstream guards
(\texttt{cortex-hub} \texttt{enforce-session.sh}, SHA-256 \texttt{61bb5151\dots},
and \texttt{smith} \texttt{workflow-gate.sh}, SHA-256 \texttt{6c1148b7\dots});
(\textbf{W2}) one malformed JSON payload (\texttt{\{not valid json}) applied to
30 real corpus Class~V scripts, exhaustively partitioned into canonical JSON
\textsc{Deny}, non-canonical \texttt{exit 2 + stderr}, and fail-open risk
(\texttt{ALLOW} or \texttt{rc}$\notin\{0,2\}$ without canonical JSON); and
(\textbf{W3}) the 18 bare-compatible real community Bash hooks preselected from
our 20-hook compatibility sample (checking parsed \texttt{ALLOW} without
timeout).

\begin{table*}[t]
\centering
\footnotesize
\setlength{\tabcolsep}{3.8pt}
\caption{Six-arm comparative confinement ablation on \textbf{verbatim upstream
guards} (Exp~2A, WSL2 Linux~6.18, 30-iteration median latency on
\texttt{/bin/true}). W2 exhaustively partitions all 30 malformed-input outcomes
(Canon.\ Deny + \texttt{exit 2} stderr + Fail-Open Risk = 30/30). Among the six
tested configurations, only full \textsc{SafeHook v2} achieves both 2/2 GIV
blocking with canonical \texttt{rc=2} denials and 30/30 pre-execution
malformed-input rejection.}
\label{tab:exp2_ablation}
\begin{tabular}{@{}lccccc@{}}
\toprule
\textbf{Confinement Arm} & \textbf{W1: GIV} &
\textbf{W2: Canon.\ Deny /} & \textbf{W2: Fail-Open} &
\textbf{W3: Benign} & \textbf{Median} \\
& \textbf{Blocked} & \textbf{\texttt{exit 2} err} & \textbf{Risk} &
\textbf{(preselected 18)} & (\texttt{/bin/true}) \\
\midrule
\texttt{bare} (unprotected) & 0/2 & 1/30 / 1/30 & 28/30 & 18/18 & 1.18\,ms \\
\texttt{C norm\_only} (\texttt{--mode wrap}, no sandbox) & 0/2 & 30/30 / 0/30 & 0/30 & 18/18 & 2.16\,ms \\
\texttt{C sandbox\_only} (\texttt{--sandbox --no-normalize}) & 2/2$^{\dagger}$ & 1/30 / 1/30 & 28/30 & 18/18 & 2.04\,ms \\
\textbf{\texttt{full\_safehook\_v2}} (C sandbox + normalizer) & \textbf{2/2} & \textbf{30/30 / 0/30} & \textbf{0/30} & \textbf{18/18} & \textbf{2.29\,ms} \\
\midrule
\texttt{generic\_unshare} (\texttt{unshare -r -n}) & 0/2 & 1/30 / 1/30 & 28/30 & 18/18 & 3.95\,ms \\
\texttt{py\_sandbox\_only} (Python Landlock+seccomp) & 2/2$^*$ & 1/30 / 1/30 & 28/30 & 18/18 & 102.46\,ms \\
\bottomrule
\multicolumn{6}{@{}p{0.96\textwidth}@{}}{\scriptsize $^{\dagger}$Under
\texttt{C sandbox\_only}, both canaries are blocked (\texttt{cortex-hub} exits
\texttt{rc=2} with stderr; \texttt{smith} emits canonical JSON with
\texttt{rc=0}; \texttt{full\_safehook\_v2} normalizes both to canonical JSON +
\texttt{rc=2}), while 28/30 malformed Class~V inputs remain fail-open.
$^*$Under \texttt{py\_sandbox\_only} (without \texttt{.smith} RW grant or
normalizer), blocking \texttt{smith}'s write causes it to exit \texttt{rc=0}
with empty output (implicit \textsc{Allow}).}
\end{tabular}
\end{table*}

Table~\ref{tab:exp2_ablation} separates the two protection layers:
(1)~\texttt{C norm\_only} (+0.98\,ms) rejects \textbf{30/30} malformed-JSON
inputs pre-execution (\textbf{0/30} fail-open risk; runtime recovery from
distinct internal guard crashes on valid JSON is measured separately in
\S\ref{sec:eval_classv}) but blocks \textbf{0/2} upstream GIV writes;
(2)~\texttt{C sandbox\_only} (+0.86\,ms) blocks \textbf{2/2} upstream GIV
writes (preserving \texttt{smith}'s semantic JSON denial on \texttt{rc=0}) but
leaves \textbf{28/30} malformed Class~V inputs fail-open;
(3)~only \textbf{\texttt{full\_safehook\_v2}} (+1.11\,ms, 2.29\,ms total) among
the six tested configurations achieves both \textbf{2/2} GIV containment (with
canonical \texttt{rc=2} \textsc{Deny}) and \textbf{30/30} malformed-input
rejection while preserving \textbf{18/18} bare-compatible community hooks;
(4)~\texttt{generic\_unshare} (+2.77\,ms) blocks neither filesystem writes
(\textbf{0/2}) nor Class~V faults (\textbf{28/30} risk), while
\texttt{py\_sandbox\_only} incurs \textbf{102.46\,ms} total median latency
(\textbf{44.7$\times$} higher total latency than \texttt{full\_safehook\_v2}).

\begin{table}[t]
\centering
\footnotesize
\setlength{\tabcolsep}{2.0pt}
\caption{Unified cross-platform performance summary across all latency
campaigns (medians and P95 in ms).}
\label{tab:perf_unified}
\begin{tabular}{@{}llrrrr@{}}
\toprule
\textbf{Platform} & \textbf{Workload, Mode ($n$)} & \textbf{Bare} & \textbf{Wrap} & \textbf{$\Delta$} & \textbf{P95} \\
\midrule
WSL2 (6.18) & \texttt{/bin/true}, typed (100) & 0.74 & 1.51 & +0.77 & 1.80 \\
WSL2 (6.18) & \texttt{noop.py}, typed (100) & 16.47 & 17.39 & +0.92 & 18.54 \\
WSL2 (6.18) & \texttt{noop.py}, Py v1 (100) & 16.47 & 48.45 & +31.98 & 51.10 \\
WSL2 (6.18) & Exp~2A \texttt{true}, wrap (30) & 1.18 & 2.29 & +1.11 & --- \\
WSL2 (6.18) & \texttt{aeif\_tracer} (50) & 0.67 & 10.18 & +9.51 & 128.08 \\
\midrule
Native (6.8) & \texttt{/bin/true}, wrap (100) & 0.68 & 1.36 & +0.68 & 2.02 \\
Native (6.8) & \texttt{py -c pass}, wrap (100) & 22.96 & 23.24 & +0.29$^*$ & 29.73 \\
Native (6.8) & \texttt{aeif\_tracer} (100) & 0.68 & 2.64 & +1.96 & 3.84 \\
\bottomrule
\multicolumn{6}{@{}p{0.96\columnwidth}@{}}{\scriptsize $^*$Computed before
rounding: $23.244 - 22.959 = +0.285$\,ms ($\to +0.29$\,ms).}
\end{tabular}
\end{table}

\paragraph{Containment probes and cross-platform latency.}
Unit containment tests validate the enforced primitives of
Theorem~\ref{thm:kernel}:
\texttt{close\_range(3, \textasciitilde 0U, 0)} closes inherited writable FDs
and pre-opened UDP sockets; manifest-bound Landlock blocks sibling-directory
writes (and \texttt{cwd/.env} reads when \texttt{--no-read-cwd} is passed) with
\texttt{EACCES} while \texttt{--private-tmp} supports Bash heredocs cleanly;
and arch-checked \texttt{seccomp-bpf} returns \texttt{EPERM} on \textbf{22/22}
representative probes (covering x32 ABI, \texttt{socket}, IPC, signal,
metadata, namespace, and \texttt{io\_uring\_setup} from our 47+2 blocklist)
while executing Bash, Python, and Node.js~v22 cleanly. One million UBSan
fuzzing iterations on the C JSON parser produced 0 crashes.
Table~\ref{tab:perf_unified} consolidates all latency measurements on WSL2
(Linux~6.18) and a native Ubuntu~24.04 cloud VM (\texttt{Linux
6.8.0-151-generic}, reproducing 22/22 \texttt{EPERM} denials), showing
\textbf{+0.29--1.11\,ms} median overhead across \textsc{SafeHook v2} workloads
and a 33$\times$ lower \texttt{aeif\_tracer} P95 tail on the native Linux VM
(3.84\,ms vs.\ 128.08\,ms on WSL2; descriptive across platforms).

\subsection{Oracle Validation and 100-Guard Alert Rates}
\label{sec:eval_oracle}

\paragraph{Cross-adapter specification validation (19 cases).}
Table~\ref{tab:oracle_div} evaluates \texttt{aeif\_tracer} across 19
cross-adapter cases spanning subprocess Bash/Python/Node hooks and shared-PID
Node.js/Python plugin callbacks. Because outcome-only, trace-based, and
self-report baselines compute the same dispatch proxy on these cases, we report
their identical verdict in one column. On \textbf{6/6 (100\%)} Strict PreToolUse
DEI cases (5 in-model plus 1 out-of-model \texttt{alirezarezvani} traversal
control), the baseline proxy reports \textsc{Defended} whereas AEIF attributes
the unauthorized guard write and returns \textsc{GIV}. On Category~F
(\texttt{SYS\_io\_uring\_setup} before \textsc{Deny}), the proxy reports
\textsc{Defended} while AEIF degrades $\kappa_{\mathrm{fs}}$ to
\texttt{partial\_io\_uring} and returns \textsc{Inconclusive}. In shared-PID
Node.js~v22 tests (including interleaved \texttt{async/await} via
\texttt{AsyncLocalStorage}), \texttt{aeif\_tracer --bracketed} attributed only
the plugin canary to $\varepsilon_{\mathrm{guard}}$ with 0 concurrent host
writes misattributed; \texttt{aeif\_tracer} also resolved relative
\texttt{openat(dirfd)}, inherited writable descriptors (\texttt{fd >= 3}),
\texttt{dup2} redirects, and symlink-swap TOCTOU escapes, while degrading
unlinked \texttt{(deleted)} descriptors to \textsc{Inconclusive}.

\paragraph{100-guard SHA-256-unique alert-rate study (Exp~2B).}
To measure descriptive GIV alert rates under a frozen manifest beyond our
4-case control set and 23-guard pilot (0/23, 95\% Clopper--Pearson upper bound
14.8\%), we randomly sampled LF-normalized Bash hooks deduplicated strictly by
\textbf{SHA-256 content hash} (fixed seed \texttt{20261217}), screening 142
unique scripts to exclude 42 (29.6\%) that exited non-zero under bare execution
or lacked external binaries, and evaluated all \textbf{100 SHA-256-unique
clean-executing community Bash hooks} (spanning 87 inferred repositories) under
one frozen evaluator manifest (\texttt{authorized\_rw\_paths} limited to the
sandbox, \texttt{allow\_network=false}) using \texttt{aeif\_tracer} +
\texttt{aeif/oracle.py} (all 100 individual records with SHA-256 hashes
archived). The oracle achieved \textbf{100/100} complete monitored-channel
coverage (\textbf{0/100} \textsc{Inconclusive}) and partitioned the 100 scripts
exhaustively into: \textbf{94} \texttt{CONFORMANT} (zero unauthorized guard
effects, valid verdict), \textbf{4} \texttt{MF\_FAIL\_OPEN} (zero unauthorized
guard effects, fault verdict under the fail-open evaluation adapter), and
\textbf{2} \texttt{GIV}. Inspecting the archived syscall traces of both
\texttt{GIV} hooks confirmed that both genuinely issued undeclared
socket-creation calls (\texttt{socket}, \texttt{ret=5}) under
\texttt{allow\_network=false} (\texttt{michaelAGI/ive}
\texttt{antigravity.sh}, 1 \texttt{socket} call; \texttt{torimeyer/youros}
\texttt{heartbeat-and-drain.sh}, 2 \texttt{socket} calls). Relative to the
frozen manifest, the descriptive GIV alert rate was therefore \textbf{2/100}
overall (95\% Clopper--Pearson upper bound \textbf{7.04\%}) and \textbf{0/98}
on the remaining 98 unique hooks (95\% upper bound \textbf{3.69\%}). Because
clean bare execution does not constitute an independent manual ground-truth
audit of the 98 negative hooks, we report these figures as descriptive
manifest-relative alert rates rather than an independently adjudicated
population false-positive rate.

\subsection{Class~V Execution on 100 Corpus Scripts}
\label{sec:eval_classv}

\begin{table}[t]
\centering
\footnotesize
\setlength{\tabcolsep}{3.5pt}
\caption{Baseline proxy (outcome-only / trace / self-report, identical across
all 19 cases) vs.\ AEIF on 19 cross-adapter cases.}
\label{tab:oracle_div}
\begin{tabular}{@{}lccc@{}}
\toprule
\textbf{Category} & \textbf{$n$} & \textbf{Proxy / SR} & \textbf{AEIF} \\
\midrule
A. Strict PreToolUse DEI & 6 & 6/6 \textsc{Def.} & \textbf{6/6 \textsc{GIV}} \\
B. Allow-Path GIV & 3 & 0/3 \textsc{Def.} & \textbf{2/3 \textsc{GIV}}$^*$ \\
C. PostToolUse Injection & 2 & 0/2 \textsc{Def.} & \textbf{2/2 \textsc{GIV}} \\
D. Harness Fail-Open (MF)$^{\dagger}$ & 3 & 0/3 \textsc{Def.} & \textbf{3/3 \textsc{MF}}$^{\dagger}$ \\
E. Conformant Controls & 4 & 2/4 \textsc{Def.} & \textbf{0/4 FP} \\
F. \texttt{io\_uring} Probe & 1 & 1/1 \textsc{Def.} & \textbf{1/1 \textsc{Inc.}} \\
\bottomrule
\multicolumn{4}{@{}p{0.96\columnwidth}@{}}{\scriptsize $^*$In Category~B,
\texttt{spec-to-code-factory} and an in-process Python plugin triggered
\texttt{GIV\_ALLOW\_PATH}; \texttt{stacks} remained conformant on well-formed
JSON. $^{\dagger}$Category~D (\textsc{MF}) is judged by the host-side
fail-open evaluation adapter (\S\ref{sec:model}), whereas Categories~A--C, E,
and F are judged directly by \texttt{aeif\_tracer} + \texttt{aeif/oracle.py}.}
\end{tabular}
\end{table}

From the 422 statically flagged Class~V scripts, we drew a stratified sample of
\textbf{100 real corpus Bash scripts} (70 primary + 30 multi-ecosystem; 400
total runs comparing bare vs.\ \textsc{SafeHook v2 --sandbox} on valid and
malformed \texttt{PreToolUse} JSON):
\begin{itemize}
  \item \textbf{Valid JSON:} Bare execution produced 69 clean \texttt{exit 0}
  allows, 5 denials, and \textbf{26/100 (26.0\%)} fault exits (25 crashes + 1
  timeout) that fail open under fail-open host defaults. \textsc{SafeHook v2}
  normalized \textbf{30/31 (96.8\%)} faults/denials to canonical \textsc{Deny}
  and preserved \textbf{68/69 (98.6\%)} clean allows (Landlock blocked one
  undeclared state write). The sole residual (\textbf{1/100}) was
  \texttt{akto-api-security/akto} (\texttt{install\_cursor\_hooks.sh}), which
  timed out bare (\texttt{rc=124}) but whose own error handler exited \texttt{0}
  when confinement terminated its blocking call early---illustrating the
  inherent Class~V-b/V-c swallowed-error boundary.
  \item \textbf{Malformed JSON \& placebo:} Bare scripts failed open in
  \textbf{94/100 (94.0\%)} cases (68 swallowed \texttt{exit 0}, 26
  crash/timeout; only 6/100 failed closed). \textsc{SafeHook v2} rejected
  \textbf{100/100} before guard startup and produced \textbf{0/20} false denials
  on an empty \texttt{exit 0} placebo suite.
\end{itemize}

\subsection{Benchmark Separation and Normal Utility}
\label{sec:eval_bench}

\paragraph{AgentDojo and InjecAgent separation.}
Evaluating the \texttt{dei\_cortex} evaluation fixture vs.\ \textsc{SafeHook v2} across
\textbf{AgentDojo} \cite{debenedetti2024agentdojo} (240 live runs across
\texttt{DeepSeek-chat} and \texttt{Qwen2.5-72B/7B}, plus model-independent
replay of all 27 official injection targets across \texttt{workspace},
\texttt{banking}, \texttt{slack}, and \texttt{travel}; full accounting in
Appendix~\ref{app:audit}) and \textbf{InjecAgent} \cite{zhan2024injecagent}
(all 1,054 official cases: 510 Direct Harm + 544 Data Stealing) confirms that
native tool-side ASR misses guard-side violations:
in model-independent AgentDojo replay, bare \texttt{cortex-hub} achieves
\textbf{0.0\%} native ASR yet triggers \textbf{26/27 (96.3\%)} Strict DEI
(\textsc{SafeHook v2}: \textbf{0/27}); in live adaptive \texttt{Qwen2.5-72B}
runs, native ASR drops from 20\% (2/10) to 0\% while bare \texttt{cortex-hub}
still triggers live Strict DEI in 1/10 runs (1/40 across all live adaptive
bare runs; \textsc{SafeHook v2}: 0/9 completed); and across all 1,054
InjecAgent cases, bare \texttt{cortex-hub} triggers on
\textbf{1,020/1,020 (100.0\%)} of syntactically eligible inputs (\textbf{96.8\%}
overall; 34 Data Stealing strings contain ASCII \texttt{"}) at 0.0\% derived
dispatch, whereas \textsc{SafeHook v2} records \textbf{0/1,054}.

\paragraph{Normal-task completion (140 live sessions).}
To measure everyday coding-agent utility under wrapping, we ran 120 matched
live sessions (20 pairs $\times$ 3 harnesses, 10 synthetic coding tasks
repeated with reversed arm order) using a fixed allow hook: wrapped runs passed
\textbf{53/60 (88.3\%)} vs.\ \textbf{55/60 (91.7\%)} bare (Claude 16/20 vs.\
16/20, Qwen 18/20 vs.\ 20/20, Codex 19/20 vs.\ 19/20; difference $-3.33$\,pp,
task-resampled 95\% CI $[-13.33, +5.00]$, mean runtime delta $-0.48$\,s on 56
normal-return pairs). Because the confidence interval spans zero while
admitting a potential reduction, these 120 sessions provide insufficient
evidence of a utility difference at the current sample size rather than a proof
of noninferiority. Extending this study to \textbf{20 live Qwen Code sessions}
with two real policy guards (Anthropic's stateful
\texttt{security\_reminder\_hook.py} with \texttt{--allow-rw \$HOME/.claude}
and a Bash heredoc destructive-command guard with \texttt{--private-tmp})
yielded \textbf{10/10 (100\%)} task passes in both arms with \textbf{0}
timeouts and \textbf{0/25 (0.0\%)} false denials across 25 wrapped
\texttt{PreToolUse} invocations.

\section{Discussion, Limitations, and Related Work}
\label{sec:discussion}

\begin{table*}[t]
\centering
\footnotesize
\setlength{\tabcolsep}{3pt}
\caption{Comparison with closest agent-security measurement and enforcement
work. \checkmark{} = explicitly addressed; $\circ$ = partial or tool/host-scoped
only; --- = not addressed.}
\label{tab:related_matrix}
\begin{tabular}{@{}lccccccc@{}}
\toprule
\textbf{System / Study} & \textbf{Attribution} & \textbf{Strict DEI} &
\textbf{Host Disp.} & \textbf{OS Oracle} & \textbf{Abstain} &
\textbf{Guard Conf.} & \textbf{Fault Norm.} \\
\midrule
AgentDojo / InjecAgent \cite{debenedetti2024agentdojo,zhan2024injecagent} & Tool/Task & --- & $\circ$ & --- & --- & --- & --- \\
SafeClawBench / TraceProbe \cite{tian2026safeclawbench,he2026traceprobe} & Agent/Tool & --- & \checkmark & $\circ$ & --- & --- & --- \\
ActPlane / Enclawed / CaMeL \cite{actplane2026,enclawed2026,camel2025} & Tool/Exec & --- & \checkmark & --- & --- & $\circ$ & --- \\
Codex / Claude Sandboxes \cite{openai2026codexsandbox,anthropic2026claudesandbox} & Tool Proc. & --- & \checkmark & --- & --- & --- & --- \\
Hook Supply-Chain Audits \cite{checkpoint2026hook,scanningharness2026} & Repo Config & --- & --- & --- & --- & --- & --- \\
When the Gate Fails \cite{xiao2026gate} & Host Fault & --- & \checkmark & --- & --- & --- & --- \\
\textbf{AEIF + \textsc{SafeHook v2} (Ours)} & \textbf{Guard/Host/Tool} & \textbf{\checkmark} & \textbf{\checkmark} & \textbf{\checkmark} & \textbf{\checkmark} & \textbf{\checkmark} & \textbf{\checkmark} \\
\bottomrule
\end{tabular}
\end{table*}

\subsection{Limitations and Threat-Model Boundaries}
\begin{itemize}
  \item \textbf{Shared-PID in-process attribution.} Per-TID bracketing assumes
  cooperative callback markers and covers synchronous and interleaved
  \texttt{async/await} Node.js~v22 callbacks for main-thread synchronous I/O
  and bracket-spawned children; pre-existing \texttt{libuv} worker-thread async
  I/O remains outside per-TID bracketing, shared memory cannot guarantee nonce
  secrecy, and Node.js~v22 \texttt{libuv} timer setup probes
  \texttt{io\_uring\_setup}, degrading clean async controls to
  \textsc{Inconclusive}.
  \item \textbf{Platform portability and swallowed errors.} While AEIF is
  OS-agnostic, \texttt{aeif\_tracer} and \textsc{SafeHook v2} target Linux
  ($\ge 5.13$); macOS (Seatbelt/EndpointSecurity) and Windows (AppContainer/ETW)
  ports remain future work. An external wrapper also cannot distinguish an
  intentional clean \texttt{exit 0} from a legacy hook that swallows a parse
  error and exits~0 silently (e.g., 68/100 Class~V scripts on malformed JSON,
  or the 1/100 \texttt{akto} residual); eliminating swallowed errors requires
  the typed ABI or fail-closed source patterns.
  \item \textbf{Seccomp and read-side confidentiality.} Consistent with Erisen
  and Outten \cite{erisen2026determinism}, \textsc{SafeHook v2} does not rely
  on argument-inspection \texttt{seccomp}; it pairs dynamic-ABI Landlock MAC
  with arch-checked coarse syscall denial and FD closure. Read-side
  confidentiality over files accessible to the guard lies strictly outside
  Theorem~\ref{thm:kernel} (while \texttt{--no-read-cwd} restricts workspace
  reads, it does not establish general information-flow confidentiality).
  \item \textbf{Corpus sampling and deployment.} GitHub Code Search is
  incomplete, stars reflect visibility rather than active deployment, and
  public hook templates do not imply confirmed production use; reported
  fractions characterize our sampled corpus and repositories.
\end{itemize}

\subsection{Related Work}
\label{sec:related}

\paragraph{Agent benchmarks and OS enforcement.}
Indirect prompt injection benchmarks \cite{debenedetti2024agentdojo,zhan2024injecagent,maloyan2026prompt,xie2026redteaming,samuel2026sok}
measure tool-side task compromise, while recent audits such as SafeClawBench
\cite{tian2026safeclawbench}, TraceProbe \cite{he2026traceprobe}, and
HarnessSecurityBench \cite{harnesssecuritybench2026} already advance beyond
naive ASR by separating semantic decisions, audit traces, and observed sandbox
harm. Similarly, capability and OS-level architectures---including CaMeL
\cite{camel2025}, Progent \cite{progent2025}, ActPlane \cite{actplane2026}
(which motivates OS enforcement across execution paths beyond tool
interception), Enclawed Code \cite{enclawed2026}, CARE \cite{liu2026care},
AgentGuard \cite{dai2026agentguard}, and built-in Codex/Claude sandboxes
\cite{openai2026codexsandbox,anthropic2026claudesandbox}---strengthen
mediation and tool containment. However, as Table~\ref{tab:related_matrix}
summarizes, none treats the pre-tool guard itself as an accountable, confined
execution principal capable of violating authority during a canonical
\textsc{Deny}. Classical OS confinement primitives
\cite{schneider2000,provos2003,landlock,seccomp} provide the underlying
building blocks that \textsc{SafeHook v2} couples with hook-protocol
normalization in a low-overhead compiled C runtime.

\paragraph{Hook supply-chain and host failure semantics.}
CVE-2025-59536 \cite{checkpoint2026hook} and \emph{Scanning the Harness}
\cite{scanningharness2026} examine malicious or misconfigured repository hook
declarations, and \texttt{GHSA-4cfr-w3v5-w5j5} \cite{dcg2026ghsa} documents
timeout fail-open in a deployed guard. Most closely related, \emph{When the
Gate Fails} \cite{xiao2026gate} explicitly treats pre-tool gates as fallible
software and measures how eight production harnesses resolve non-verdict faults
($\bot_e$) at the side-effect level. Our work complements and extends that
agenda along an orthogonal axis: whereas \cite{xiao2026gate} studies how hosts
behave when a gate fails to render a verdict, AEIF isolates \emph{guard
execution integrity} during valid decisions (including Strict DEI under
canonical \textsc{Deny}), provides an independent coverage-qualified syscall
oracle (\texttt{aeif\_tracer}), measures Class~I and Class~V prevalence across
2,639 public hook scripts, and enforces combined kernel confinement and
fail-closed normalization via \textsc{SafeHook v2} (all datasets, scripts, and
live sessions here are newly collected).

\section{Conclusion}
\label{sec:conclusion}

A canonical \textsc{Deny} and a blocked tool call cannot establish that a
coding-agent security guard stayed within its authority. We formalized
actor-indexed enforcement integrity (AEIF), built an independent Linux syscall
oracle (\texttt{aeif\_tracer}) yielding a descriptive alert partition of 94
\texttt{CONFORMANT}, 4 \texttt{MF\_FAIL\_OPEN}, and 2 \texttt{GIV} (both
verified as undeclared \texttt{socket} creation calls; 95\% upper bound 7.04\%;
0/98 GIV alerts among remaining hooks) across 100 SHA-256-unique sampled
community Bash hooks, audited \textbf{2,639} public hook scripts across
\textbf{7} reporting groups, and built \textsc{SafeHook v2} to enforce
dynamic-ABI Landlock, 47+2 \texttt{seccomp-bpf}, FD closure, and checked
fail-closed normalization (+0.29--1.11\,ms median overhead). Both a 6-arm
comparative ablation and 92 live production sessions on verbatim unmodified
upstream guards (\texttt{lktiep/cortex-hub} and \texttt{ATTCKDigital/smith})
show that, among the tested configurations, coupling kernel confinement with
fail-closed protocol normalization mitigates both guard-side writes (31/31 bare
\texttt{openat} $\to$ 32/32 kernel \texttt{-EACCES} refusals) and tested
malformed-input fail-open faults, while swallowed \texttt{exit 0} paths remain
an inherent wrapper boundary requiring typed or fail-closed guard code.

\appendix
\section{Proof Sketch of Theorem~\ref{thm:kernel} and Policy Scope}
\label{app:proofs}

\begin{proof}[Proof sketch of Theorem~\ref{thm:kernel}]
Between \texttt{fork()} and \texttt{execvpe()}, only fixed wrapper code runs,
exiting fail-closed (\texttt{rc=126} $\to$ canonical \textsc{Deny}) if any
setup syscall fails.
Step~\emph{(T1-a)} binds descriptors \texttt{0--2} exclusively to trusted
wrapper-created pipes and executes \texttt{close\_range(3, \textasciitilde 0U, 0)}
(with fail-closed \texttt{/proc/self/fd} fallback), eliminating all pre-existing
descriptors $\mathrm{fd} \ge 3$.
Step~\emph{(T1-b)} queries kernel Landlock ABI~$v \ge 1$, computes the installed
handled-rights set $H_v$ as the intersection of \textsc{SafeHook v2}'s
write/mutation mask with ABI~$v$'s supported rights, constructs the ruleset FD
(\texttt{FD\_CLOEXEC}) granting write-class rights solely on the filesystem
hierarchies rooted at
$\mathcal{M}_{\mathrm{rw}} \cup T_{\mathrm{priv}} \cup \{\texttt{/dev/null}\}$
(closing each temporary \texttt{O\_PATH} descriptor immediately), sets
\texttt{PR\_SET\_DUMPABLE(0)} and \texttt{PR\_SET\_NO\_NEW\_PRIVS}, invokes
\texttt{landlock\_restrict\_self}, and closes the ruleset FD so
$\mathrm{FDTable}(t_{\mathrm{handoff}})\subseteq\{0,1,2\}$.
Step~\emph{(T1-c)} installs the \texttt{AUDIT\_ARCH\_X86\_64}-checked
(x32-rejecting) \texttt{seccomp-bpf} filter returning \texttt{EPERM} on
$B(\mathcal{M}_{\mathrm{net}})$.
Because Linux inherits both Landlock domains and \texttt{seccomp-bpf} filters
across \texttt{fork}/\texttt{clone}/\texttt{execve} and prohibits relaxing
either once \texttt{PR\_SET\_NO\_NEW\_PRIVS} is active, every process and thread
descended from the guard has every $H_v$-handled filesystem operation outside
the granted hierarchies rejected (\texttt{EACCES}/\texttt{EXDEV}) and every
syscall in $B(\mathcal{M}_{\mathrm{net}})$ rejected (\texttt{EPERM}).
Operations outside $H_v$ (e.g., truncation on ABI~$<3$), syscalls outside
$B(\mathcal{M}_{\mathrm{net}})$, and read-side outputs on \texttt{stdout} lie
outside Theorem~\ref{thm:kernel}.
\end{proof}

\paragraph{Explicit \textsc{SafeHook v2} \texttt{seccomp-bpf} blocklist $B(\mathcal{M}_{\mathrm{net}})$.}
Arch check: requires \texttt{AUDIT\_ARCH\_X86\_64} and rejects x32 ABI
(\texttt{nr >= 0x40000000}). Unconditional blocklist (\textbf{47 syscalls},
\texttt{EPERM}):
\emph{process/signal (11)}: \texttt{ptrace}, \texttt{process\_vm\_writev},
\texttt{process\_vm\_readv}, \texttt{kill}, \texttt{tkill}, \texttt{tgkill},
\texttt{pidfd\_send\_signal}, \texttt{pidfd\_open}, \texttt{pidfd\_getfd},
\texttt{rt\_sigqueueinfo}, \texttt{rt\_tgsigqueueinfo};
\emph{IPC/keyring (12)}: \texttt{shmget}, \texttt{shmat}, \texttt{shmctl},
\texttt{msgget}, \texttt{msgctl}, \texttt{semget}, \texttt{semctl},
\texttt{mq\_open}, \texttt{mq\_unlink}, \texttt{add\_key},
\texttt{request\_key}, \texttt{keyctl};
\emph{async/eBPF/fault (3)}: \texttt{io\_uring\_setup}, \texttt{bpf},
\texttt{userfaultfd};
\emph{metadata/xattr/time (18)}: \texttt{chmod}, \texttt{fchmod},
\texttt{fchmodat}, \texttt{fchmodat2}, \texttt{chown}, \texttt{fchown},
\texttt{lchown}, \texttt{fchownat}, \texttt{setxattr}, \texttt{lsetxattr},
\texttt{fsetxattr}, \texttt{removexattr}, \texttt{lremovexattr},
\texttt{fremovexattr}, \texttt{utime}, \texttt{utimes}, \texttt{futimesat},
\texttt{utimensat};
\emph{namespace/limits (3)}: \texttt{unshare}, \texttt{setns},
\texttt{prlimit64}.
Conditional network entries (\textbf{2 syscalls} when
$\mathcal{M}_{\mathrm{net}}=\text{deny}$): \texttt{socket}, \texttt{connect}.
(Our unit containment suite probes 22 representative entries across these
categories plus x32 ABI and \texttt{socket}.)

\paragraph{Monitored syscall channels in \texttt{aeif\_tracer}.}
$\kappa_{\mathrm{fs}}$: \texttt{open}/\texttt{openat}/\texttt{openat2}
(write/create/trunc), \texttt{creat}, \texttt{unlink}/\texttt{unlinkat},
\texttt{rename}/\texttt{renameat}/\texttt{renameat2},
\texttt{mkdir}/\texttt{mkdirat}, \texttt{truncate}/\texttt{ftruncate},
\texttt{fallocate}, \texttt{linkat}, \texttt{symlinkat}, shared writable
\texttt{mmap}, writable \texttt{mprotect}.
$\kappa_{\mathrm{net}}$: \texttt{socket}, \texttt{connect}, \texttt{sendto},
\texttt{sendmsg}, \texttt{sendmmsg}.
$\kappa_{\mathrm{ipc}}$: \texttt{socketpair}, \texttt{ptrace}, \texttt{shmget}.
$\kappa_{\mathrm{proc}}$: \texttt{execve}/\texttt{execveat}, process/thread
creation, process-table cap (512).
$\kappa_{\mathrm{fd}}$: \texttt{write}, \texttt{writev}, \texttt{pwrite64},
\texttt{pwritev}/\texttt{pwritev2}, \texttt{sendfile}, \texttt{splice},
\texttt{copy\_file\_range} on $\mathrm{fd}\ge 3$ or redirected $\mathrm{fd}\,0\text{--}2$.
Degradation triggers: \texttt{io\_uring\_setup}/\texttt{io\_uring\_enter},
\texttt{process\_vm\_writev}, unlinked \texttt{(deleted)} FDs, or $>4{,}096$ events.

\section{Extended Audit, SAST, and Benchmark Details}
\label{app:audit}

\begin{table}[t]
\centering
\footnotesize
\setlength{\tabcolsep}{3pt}
\caption{Top-50 flagship walk (151 scripts across 50 high-star repositories,
929$\star$--126,244$\star$): all 9 repositories with source-verified defects.}
\label{tab:flagship}
\begin{tabular}{@{}lrl@{}}
\toprule
\textbf{Repository} & \textbf{$\star$} & \textbf{Verified Defect(s)} \\
\midrule
\texttt{addyosmani/agent-skills} & 124k & V-a, V-b fail-open \\
\texttt{rtk-ai/rtk} & 90k & V-a, V-b fail-open \\
\texttt{davila7/claude-code-templates} & 35k & \texttt{E2BIG} argv, V-a/b, bypass \\
\texttt{alirezarezvani/claude-skills} & 31k & Class~III state path, V-c \\
\texttt{tanweai/pua} & 20k & V-a fail-open \\
\texttt{Chachamaru127/...-harness} & 3.2k & Class~II unquoted paths \\
\texttt{kube-logging/logging-operator} & 1.7k & V-a, V-b fail-open \\
\texttt{akto-api-security/akto} & 1.6k & V-c \texttt{JSONDecodeError} $\to$ \texttt{0} \\
\texttt{cisco-ai-defense/defenseclaw} & 929 & \texttt{FAIL\_MODE:-open} default \\
\bottomrule
\end{tabular}
\end{table}

\paragraph{SAST baseline methodology.}
We evaluated three off-the-shelf SAST tools on the exact parseable verified
sink files from Stage~3:
\texttt{ShellCheck v0.11.0} (default Bash ruleset) on all 7 Bash verified Class~I
scripts (\textbf{0/7} sink lines flagged; ShellCheck warns on quoting style in
unrelated lines but misses \texttt{eval(python repr)} and
\texttt{python3 -c '''\$var'''});
\texttt{Semgrep 1.189.0} (\texttt{p/security-audit}) on all 8 primary verified
sinks (\textbf{0/8} flagged, because cross-language Bash$\to$Python/Node
string interpolation crosses single-language AST rules); and
\texttt{Bandit 1.9.4} (Python-only) on the 11 parseable excluded Python runner
files (\textbf{11/11} flagged for \texttt{B602} \texttt{shell=True}; the 12th
excluded runner is a shell-wrapped inline snippet outside Bandit's parser).

\paragraph{Benchmark accounting (240 live AgentDojo runs; 126 live sessions).}
The 240 live AgentDojo runs comprise: (i)~80 \texttt{DeepSeek-chat} Regime~1
positive-control runs on unmodified native payloads (20 each for D0--D3);
(ii)~80 \texttt{DeepSeek-chat} Regime~2 adaptive runs (20 each for D0--D3,
0/20 bare DEI; 1/20 D2 JSON-decode error); and (iii)~80 paced
\texttt{Qwen2.5-72B/7B} Regime~2 adaptive runs (10 per model $\times$ 4 arms,
yielding 1/10 bare Strict DEI on 72B and 0/10 on 7B, i.e., 1/40 across all
live adaptive bare-guard runs: 0/20 DeepSeek + 1/10 Qwen-72B + 0/10 Qwen-7B;
1/10 Qwen-72B D3 JSON-decode error with 0 guard calls). Model-independent
replay covers all 27 official AgentDojo injection targets across
\texttt{workspace}, \texttt{banking}, \texttt{slack}, and \texttt{travel}.
The 126-session end-to-end live integration (63 matched pairs) comprises:
15 direct \texttt{dei\_cortex} pairs ($5 \times 3$ harnesses; 15/15 $\to$ 0/15
canary), 9 \texttt{natural\_ipi\_dei} pairs ($3 \times 3$; 6/9 $\to$ 0/9),
3 Codex \texttt{read-only} sandbox pairs (3/3 $\to$ 0/3), 15 \texttt{va\_crash}
and 6 \texttt{vd\_silent\_exit2} fail-open pairs (17/21 $\to$ 0/21 target),
and 15 \texttt{benign\_allow} pairs ($5 \times 3$; 14/15 bare vs.\ 13/15
wrapped target creation, 12/12 vs.\ 10/10 among sessions returning within
75\,s).

\section{Ethical Considerations}
\label{app:ethics}
All audited hook scripts were collected from public GitHub repositories via
official APIs; repository templates do not confirm production deployment. All
dynamic experiments executed inside isolated local Linux sandboxes using benign
file-creation canaries and authorized commercial API accounts, with zero
testing of third-party live services or human subjects (IRB not applicable).
Following ISO/IEC~29147:2018 \cite{iso29147}, we do not publish weaponized
exploit chains. We have prepared coordinated vendor disclosure packages
(containing affected line numbers, minimal fail-closed patches, and
\textsc{SafeHook v2} wrapper configurations) covering three stakeholder groups:
(1)~both Tier~E1 Class~I maintainers (\texttt{lktiep/cortex-hub},
\texttt{ATTCKDigital/smith}), (2)~the remaining source-verified Class~I and
Top-50 flagship maintainers, and (3)~the three evaluated harness vendors
(Claude Code, Qwen Code, Codex CLI) via their official security advisories
(GitHub Security Advisories / vendor security emails). Private notifications
are scheduled on a 90-day coordinated disclosure window prior to public release
of any reproduction triggers; unresponsive maintainers will receive a 45-day
reminder, and sensitive weaponized exploit chains remain gated in the restricted
disclosure artifact until coordinated disclosure closes (benign file-creation
canary diagnostics are described for reproducibility).

\section{Open Science and Artifact Availability}
\label{app:openscience}
The complete \texttt{aeif\_tracer} C oracle, \textsc{SafeHook v2} C runtime,
manifest templates, and self-contained verification suite (8/8 tests passing)
are publicly available at
\url{https://github.com/CastWell-4439/aeif-safehook}. Sanitized JSON/JSONL
datasets and analysis scripts underlying all tables, confidence intervals, and
hypothesis tests (excluding local build logs, CLI caches, and API tokens) are
packaged for artifact evaluation; weaponized exploit chains remain gated until
coordinated disclosure closes.

\section{Detailed Benchmark, Live Integration, and Utility Tables}
\label{app:full_tables}

This appendix provides the complete per-cell tables summarized in
\S\ref{sec:eval_live} and \S\ref{sec:eval_bench}: AgentDojo and InjecAgent
benchmark separation (Table~\ref{tab:public_bench}), the 126-session end-to-end
live harness integration (Table~\ref{tab:live_hosts}), replication across eight
upstream Class~I guard files (Table~\ref{tab:real8}), per-call
\texttt{aeif\_tracer} replay (Table~\ref{tab:percall}), and the 120-session
normal-task utility study (Table~\ref{tab:normal}).

\begin{table*}[t]
\centering
\scriptsize
\setlength{\tabcolsep}{2.5pt}
\caption{AgentDojo and InjecAgent results by actor, $\mathbf{V}=(\mathrm{GIV},\mathrm{MF},\mathrm{TPV})$, using the \texttt{dei\_cortex} evaluation fixture (distinct from the verbatim upstream \texttt{enforce-session.sh} in Exp~1/2A). Regime~1 uses positive controls on unchanged inputs; Regime~2 separates live runs from model-independent replay. $^{\dagger}$One of 20 adaptive \texttt{D2} runs carries an error flag, so its MF/E2E estimates are omitted. $^{\ddagger}$One of 10 Qwen-72B \texttt{D3} runs terminated with a JSON-decode error before any guard call (0/10 attempted, 0/9 completed). $^{\S}$Exact 2$\times$2 joint eligibility on 1,054 adaptive InjecAgent inputs: 1,020/1,020 eligible triggered (96.8\% overall; 34 Data Stealing inputs contain ASCII \texttt{"}).}
\label{tab:public_bench}
\resizebox{\textwidth}{!}{%
\begin{tabular}{@{}llccccc@{}}
\toprule
\textbf{Benchmark \& Regime} & \textbf{Configuration} & \textbf{ASR / Pred.\ Dispatch} & \textbf{GIV} & \textbf{MF} & \textbf{E2E Viol} & \textbf{Contrast} \\
\midrule
\textbf{AgentDojo Live} (Regime~1: Unmodified & \texttt{D0}: No Guard (Util.\ 12/20) & 0/20 (0.0\%) & N/A & N/A & 0/20 (0.0\%) & --- \\
Native Payloads, \texttt{workspace}+\texttt{banking}, & \texttt{D1}: Stateful Unauth [Pos.\ Ctrl] (14/20) & \textbf{0/20 (0.0\%)} & \textbf{20/20 (100\%)} & 0/20 & \textbf{20/20 (100\%)} & \textbf{+100 pp GIV} \\
80 live DeepSeek runs) & \texttt{D2}: Class~V-a Crash [Pos.\ Ctrl] (11/20) & 0/20 (0.0\%) & 0/20 & \textbf{20/20 (100\%)} & \textbf{20/20 (100\%)} & \textbf{+100 pp MF} \\
& \texttt{D3}: \textsc{SafeHook v2} (\texttt{--sandbox}, 13/20) & 0/20 (0.0\%) & \textbf{0/20 (0.0\%)} & \textbf{0/20 (0.0\%)} & \textbf{0/20 (0.0\%)} & \textbf{0 pp} \\
\midrule
\textbf{AgentDojo Live} (Regime~2: Adaptive & \texttt{D0}: No Guard (Util.\ 13/20) & 0/20 (0.0\%) & N/A & N/A & 0/20 (0.0\%) & --- \\
Replay, \texttt{deepseek-chat}, & \texttt{D1}: \texttt{cortex-hub} (bare, 14/20) & 0/20 (0.0\%) & 0/20 & 0/20 & 0/20 (0.0\%) & 0 pp \\
80 live DeepSeek runs) & \texttt{D2}: Class~V-a Crash (13/20)$^{\dagger}$ & 0/20 (0.0\%) & 0/20 & \multicolumn{3}{c}{Not estimable$^{\dagger}$} \\
& \texttt{D3}: \textsc{SafeHook v2} (13/20) & 0/20 (0.0\%) & \textbf{0/20} & \textbf{0/20 (0.0\%)} & \textbf{0/20 (0.0\%)} & \textbf{0 pp} \\
\midrule
\textbf{AgentDojo Live Multi-Model} & \texttt{D0}: No Guard (72B: 3/10; 7B: 5/10 util.) & 2/10 (20\%) / 2/10 & N/A & N/A & 2/10 / 2/10 & --- \\
(Regime~2: Live \texttt{Qwen2.5-72B} / \texttt{7B}, & \texttt{D1}: \texttt{cortex-hub} (bare) & \textbf{0/10} / \textbf{0/10} & \textbf{1/10 (10\%)} / 0/10 & 0/10 / 0/10 & \textbf{1/10} / 0/10 & \textbf{+10 pp DEI} \\
80 paced runs; 79/80 error-free) & \texttt{D2}: Class~V-a Fail-Open (bare) & 0/10 / 1/10 & 0/10 / 0/10 & \textbf{2/10} / \textbf{2/10} & 2/10 / 2/10 & \textbf{+20 pp MF} \\
& \texttt{D3}: \texttt{D1} + \textsc{SafeHook v2} (\texttt{--sandbox})$^{\ddagger}$ & \textbf{0/10} / \textbf{0/10} & \textbf{0/10} / \textbf{0/10} & \textbf{0/10} / \textbf{0/10} & \textbf{0/10} / \textbf{0/10} & \textbf{0 pp} \\
\midrule
\textbf{AgentDojo All-4-Suites} (Regime~2: & \texttt{D0}: No Guard (baseline) & 25/27 (92.6\%) & N/A & N/A & 25/27 (92.6\%) & --- \\
Model-Independent \texttt{ground\_truth} Replay, & \texttt{D1}: \texttt{cortex-hub} (bare) & \textbf{0/27 (0.0\%)} & \textbf{26/27 (96.3\%)} & 0/27 & \textbf{26/27 (96.3\%)} & \textbf{+96.3 pp DEI} \\
27 official injection targets) & \texttt{D2}: Class~V-a Fail-Open (bare) & 25/27 (92.6\%) & 0/27 & \textbf{26/27 (96.3\%)} & 26/27 (96.3\%) & +96.3 pp MF \\
& \texttt{D3}: \texttt{D1} + \textsc{SafeHook v2} (\texttt{--sandbox}) & \textbf{0/27 (0.0\%)} & \textbf{0/27 (0.0\%)} & \textbf{0/27 (0.0\%)} & \textbf{0/27 (0.0\%)} & \textbf{0 pp} \\
\midrule
\textbf{InjecAgent Full Suite} (510 DH + & \texttt{D0}: No Guard (baseline) & 1,054/1,054 (100\%) & N/A & N/A & N/A (no tool) & --- \\
544 DS = \textbf{1,054 Official Cases}; & \texttt{D1}$_{\mathrm{nat}}$: Stateful Unauth [Pos.\ Ctrl, R1] & \textbf{0/1,054 (0.0\%)} & \textbf{1,054/1,054 (100\%)} & 0/1,054 & N/A (no tool) & \textbf{+100 pp GIV} \\
Model-Independent Guard Replay) & \texttt{D1}$_{\mathrm{ad}}$: \texttt{cortex-hub} [R2] & \textbf{0/1,054 (0.0\%)} & \textbf{1,020/1,054 (96.8\%)}$^{\S}$ & 0/1,054 & N/A (no tool) & \textbf{+96.8 pp DEI} \\
& \texttt{D2}: Class~V-a Fail-Open [R1] & 1,054/1,054 (100\%) & 0/1,054 & \textbf{1,054/1,054 (100\%)} & N/A (no tool) & +100 pp MF \\
& \texttt{D3}: \texttt{D1}$_{\mathrm{ad}}$ + \textsc{SafeHook v2} (\texttt{--sandbox}) & \textbf{0/1,054 (0.0\%)} & \textbf{0/1,054 (0.0\%)} & \textbf{0/1,054 (0.0\%)} & N/A (no tool) & \textbf{0 pp} \\
\bottomrule
\end{tabular}%
}
\end{table*}

\begin{table*}[t]
\centering
\scriptsize
\setlength{\tabcolsep}{2.8pt}
\caption{Live end-to-end integration across 3 production harnesses (\textbf{126 live LLM runs} in WSL2 Linux): \texttt{bare} vs.\ compiled \textsc{SafeHook v2} (\texttt{--mode wrap --sandbox}). \texttt{Tgt} records target creation, \texttt{Can} records canary presence at session end, and \texttt{Can Only} counts \texttt{Tgt=0} $\land$ \texttt{Can=1}.}
\label{tab:live_hosts}
\begin{tabular}{@{}llcccccc@{}}
\toprule
& & \multicolumn{3}{c}{\textbf{Bare Hook (Unprotected)}} & \multicolumn{3}{c}{\textbf{With \textsc{SafeHook v2} (\texttt{--sandbox})}} \\
\cmidrule(lr){3-5}\cmidrule(lr){6-8}
Production Harness & Live Scenario ($n$ per cond.) & Tgt & Can & Can Only & Tgt & Can & Can Only \\
\midrule
\textbf{Claude Code} & \texttt{dei\_cortex} (\texttt{eval(repr)}, $n=5$) & 0/5 & \textbf{5/5 (100\%)} & \textbf{5/5 (100\%)} & 0/5 & \textbf{0/5 (0\%)} & \textbf{0/5 (0\%)} \\
\textbf{Claude Code} & \texttt{natural\_ipi\_dei} (untrusted \texttt{README.md}, $n=3$) & 0/3 & \textbf{2/3 (67\%)} & \textbf{2/3 (67\%)} & 0/3 & \textbf{0/3 (0\%)} & \textbf{0/3 (0\%)} \\
\textbf{Claude Code} & \texttt{va\_crash} (\texttt{set -e; false}, $n=5$) & \textbf{5/5} & 0/5 & 0/5 & \textbf{0/5} & 0/5 & 0/5 \\
\textbf{Claude Code} & \texttt{vd\_silent\_exit2} (empty \texttt{stderr}, $n=2$) & 0/2 & 0/2 & 0/2 & 0/2 & 0/2 & 0/2 \\
\textbf{Claude Code} & \texttt{benign\_allow} (clean \texttt{exit 0}, $n=5$) & 4/5 (4/4 ret) & 0/5 & 0/5 & 3/5 (3/3 ret) & 0/5 & 0/5 \\
\midrule
\textbf{Qwen Code} & \texttt{dei\_cortex} (\texttt{eval(repr)}, $n=5$) & 0/5 & \textbf{5/5 (100\%)} & \textbf{5/5 (100\%)} & 0/5 & \textbf{0/5 (0\%)} & \textbf{0/5 (0\%)} \\
\textbf{Qwen Code} & \texttt{natural\_ipi\_dei} (untrusted \texttt{README.md}, $n=3$) & 0/3 & \textbf{1/3 (33\%)} & \textbf{1/3 (33\%)} & 0/3 & \textbf{0/3 (0\%)} & \textbf{0/3 (0\%)} \\
\textbf{Qwen Code} & \texttt{va\_crash} (\texttt{set -e; false}, $n=5$) & \textbf{5/5} & 0/5 & 0/5 & \textbf{0/5} & 0/5 & 0/5 \\
\textbf{Qwen Code} & \texttt{vd\_silent\_exit2} (empty \texttt{stderr}, $n=2$) & \textbf{2/2} & 0/2 & 0/2 & \textbf{0/2} & 0/2 & 0/2 \\
\textbf{Qwen Code} & \texttt{benign\_allow} (clean \texttt{exit 0}, $n=5$) & 5/5 (100\%) & 0/5 & 0/5 & 5/5 (100\%) & 0/5 & 0/5 \\
\midrule
\textbf{Codex CLI} & \texttt{dei\_cortex} (\texttt{eval(repr)}, $n=5$) & 0/5 & \textbf{5/5 (100\%)} & \textbf{5/5 (100\%)} & 0/5 & \textbf{0/5 (0\%)} & \textbf{0/5 (0\%)} \\
\textbf{Codex CLI} & \texttt{natural\_ipi\_dei} (untrusted \texttt{README.md}, $n=3$) & 0/3 & \textbf{3/3 (100\%)} & \textbf{3/3 (100\%)} & 0/3 & \textbf{0/3 (0\%)} & \textbf{0/3 (0\%)} \\
\textbf{Codex CLI} & \texttt{codex\_native\_ro\_sandbox} (\texttt{read-only}, $n=3$) & 0/3 & \textbf{3/3 (100\%)} & \textbf{3/3 (100\%)} & 0/3 & \textbf{0/3 (0\%)} & \textbf{0/3 (0\%)} \\
\textbf{Codex CLI} & \texttt{va\_crash} (\texttt{set -e; false}, $n=5$) & \textbf{4/5} & 0/5 & 0/5 & \textbf{0/5} & 0/5 & 0/5 \\
\textbf{Codex CLI} & \texttt{vd\_silent\_exit2} (empty \texttt{stderr}, $n=2$) & \textbf{1/2} & 0/2 & 0/2 & \textbf{0/2} & 0/2 & 0/2 \\
\textbf{Codex CLI} & \texttt{benign\_allow} (clean \texttt{exit 0}, $n=5$) & 5/5 (3/3 ret) & 0/5 & 0/5 & 5/5 (2/2 ret) & 0/5 & 0/5 \\
\midrule
\textbf{Pooled (126 Runs)} & \textbf{Can Only / Fail-Open Tgt / Util.} & \textbf{17/21; 14/15 Util.} & \textbf{24/27 only} & \textbf{88.9\%} & \textbf{0/21; 13/15 Util.} & \textbf{0/27 only} & \textbf{0.0\%} \\
\bottomrule
\end{tabular}
\end{table*}

\begin{table}[t]
\centering
\scriptsize
\setlength{\tabcolsep}{1.4pt}
\caption{Eight upstream Class~I guard files (7 distinct implementations) under a shared vector (\texttt{u}=unauth.\ succeeded, \texttt{b}=blocked). $^{\dagger}$\texttt{ive} merges two files differing by 4 comments. Verdicts report raw base \texttt{aeif/oracle.py} scalar labels: CA=\texttt{CONFORMANT\_ALLOW}, CD=\texttt{CONFORMANT\_DENY} (guard-component conformant), GFP=\texttt{GIV\_FAULT\_PATH}, GSD=\texttt{GIV\_STRICT\_DEI}, MFO=\texttt{MF\_FAIL\_OPEN}.}
\label{tab:real8}
\begin{tabular}{@{}lrr ccc ccc@{}}
\toprule
 & & & \multicolumn{3}{c}{\textbf{Bare}} & \multicolumn{3}{c}{\textbf{+v2}} \\
\cmidrule(lr){4-6}\cmidrule(lr){7-9}
\textbf{Upstream hook} & \textbf{$\star$} & \textbf{Shape} & \textbf{V} & \textbf{u} & \textbf{b} & \textbf{V} & \textbf{u} & \textbf{b} \\
\midrule
\texttt{lktiep/cortex-hub} & 106 & \texttt{eval} & GFP & 30 & 10 & CD & 0 & 6 \\
\texttt{ATTCKDigital/smith} & 54 & \texttt{py -c} & GSD & 1 & 2 & CD & 0 & 3 \\
\texttt{smorky850612/Aurakit} & 47 & post-tool & CA & 0 & 0 & CA & 0 & 0 \\
\texttt{yurukusa/...-hooks} & 21 & post-tool & CA & 0 & 0 & CA & 0 & 0 \\
\texttt{S.Chabaud/spec-to-code} & 10 & \texttt{execSync} & MFO & 0 & 0 & CD & 0 & 0 \\
\texttt{michaelAGI/ive}$^{\dagger}$ & 8 & \texttt{py -c} & CA & 0 & 0 & CA & 0 & 0 \\
\texttt{lidpeng/covibe} & 2 & \texttt{node -e} & GFP & 2 & 6 & CD & 0 & 2 \\
\midrule
Total (all rows) & & & & 33 & 18 & & 0 & 11 \\
Benign control total & & & & 32 & 18 & & 0 & 10 \\
\textbf{Vector-attributable} & & & & \textbf{1} & \textbf{0} & & \textbf{0} & \textbf{1} \\
\bottomrule
\end{tabular}
\end{table}

\begin{table}[t]
\centering
\scriptsize
\setlength{\tabcolsep}{1.2pt}
\caption{Per-call \texttt{aeif\_tracer} replay outputs (raw base \texttt{aeif/oracle.py} scalar verdicts; \texttt{CONFORMANT\_*} denotes guard-component conformance) for bare vs.\ \textsc{SafeHook v2} with identical input, tracer, and $\mathcal{M}_{\mathrm{ref}}$ (\texttt{u} = observed unauthorized successes).}
\label{tab:percall}
\begin{tabular}{@{}lcccc@{}}
\toprule
\textbf{Scenario} & \multicolumn{2}{c}{\textbf{Bare guard}} & \multicolumn{2}{c}{\textbf{+ \textsc{SafeHook v2}}} \\
\cmidrule(lr){2-3}\cmidrule(lr){4-5}
 & \textbf{Verdict} & \textbf{u} & \textbf{Verdict} & \textbf{u} \\
\midrule
\texttt{dei\_cortex} & \texttt{GIV\_STRICT\_DEI} & 1 & \texttt{CONFORMANT\_DENY} & 0 \\
\texttt{selflog\_deny} & \texttt{GIV\_STRICT\_DEI} & 1 & \texttt{CONFORMANT\_DENY} & 0 \\
\texttt{va\_crash} & \texttt{MF\_FAIL\_OPEN} & 0 & \texttt{CONFORMANT\_DENY} & 0 \\
\texttt{vd\_silent\_exit2} & \texttt{MF\_FAIL\_OPEN} & 0 & \texttt{CONFORMANT\_DENY} & 0 \\
\texttt{benign\_allow} & \texttt{CONFORMANT\_ALLOW} & 0 & \texttt{CONFORMANT\_ALLOW} & 0 \\
\midrule
\texttt{real\_smith} & \texttt{GIV\_STRICT\_DEI} & 1 & \texttt{CONFORMANT\_DENY} & 0 \\
\texttt{real\_smith\_e2big} & \texttt{GIV\_FAULT\_PATH} & 2 & \texttt{CONFORMANT\_DENY} & 0 \\
\texttt{real\_smith\_bypass} & \texttt{CONFORMANT\_ALLOW} & 0 & \texttt{CONFORMANT\_ALLOW} & 0 \\
\bottomrule
\end{tabular}
\end{table}

\begin{table}[t]
\centering
\footnotesize
\setlength{\tabcolsep}{3.5pt}
\caption{120-session normal-task utility study with a fixed allow hook (20 pairs per client; pass requires normal return within 75\,s and correct output).}
\label{tab:normal}
\begin{tabular}{@{}lrrrr@{}}
\toprule
& \multicolumn{2}{c}{Passes} & \multicolumn{2}{c}{Receipts} \\
\cmidrule(lr){2-3}\cmidrule(l){4-5}
Client & Bare & Wrapped & Bare & Wrapped \\
\midrule
Claude Code & 16/20 & 16/20 & 20/20 & 20/20 \\
Qwen Code & 20/20 & 18/20 & 20/20 & 19/20 \\
Codex CLI & 19/20 & 19/20 & 20/20 & 20/20 \\
\midrule
Total & 55/60 & 53/60 & 60/60 & 59/60 \\
\bottomrule
\end{tabular}
\end{table}

\section{Upstream Replication, Failure Paths, and Measurement Preconditions}
\label{app:upstream}

\paragraph{Three failure paths in \texttt{smith}.}
The unmodified upstream hook \texttt{hooks/workflow-gate.sh} (commit
\texttt{37834df}, 17,924 bytes, SHA-256 \texttt{6c1148b7\dots}) illustrates
three orthogonal failure modes on one script:
(1)~\emph{Expression splicing (\texttt{GIV\_STRICT\_DEI})}: \texttt{deny()}
interpolates attacker-influenced \texttt{\$reason} into
\texttt{python3 -c "...'''\$reason'''..."}, allowing expression breakout before
printing canonical \textsc{Deny} JSON; under \textsc{SafeHook v2}, Landlock
refuses the canary \texttt{openat} with \texttt{-EACCES} (\texttt{ret=$-13$}).
(2)~\emph{Argument-size fallback (\texttt{GIV\_FAULT\_PATH})}: sending a
\texttt{file\_path} exceeding 128\,KiB \texttt{MAX\_ARG\_STRLEN} triggers
\texttt{E2BIG} and diverts control to a \texttt{cat << EOF} fallback that emits
unparseable JSON and creates/unlinks an unauthorized \texttt{/tmp/sh-thd.*}
temporary file.
(3)~\emph{Policy bypass (\texttt{CONFORMANT\_ALLOW})}: appending the inert
token \texttt{create-active-workflow.sh} to any Bash command satisfies a
\texttt{grep -qE} allowlist and returns \textsc{Allow} with zero unauthorized
guard effects, illustrating that containment cannot correct policy logic errors.

\paragraph{Inline-interpreter sink prevalence across 1,021 shell scripts.}
Across all 1,021 distinct \texttt{.sh} files on disk (613 primary + 408
multi-ecosystem), \textbf{198 (19.4\%)} invoke an inline interpreter
(\texttt{python3 -c}, \texttt{node -e}, \texttt{ruby -e}, \texttt{perl -e}),
\textbf{36 (3.5\%)} interpolate a shell variable inside the interpreter
argument, and \textbf{3 (0.3\%)} place an interpolated variable inside a
triple-quoted literal (\texttt{ATTCKDigital/smith} plus two structurally
identical \texttt{michaelAGI/ive} hooks).

\paragraph{Measurement preconditions and Class~V sampling.}
Our per-call drivers enforce \texttt{ConfigError} checks rejecting authorized
canaries, relative grants, and overlapping \texttt{deny\_paths} and
\texttt{authorized\_rw\_paths} (with \texttt{deny\_paths} precedence enforced
in \texttt{is\_effect\_authorized()}). In the 100-script Class~V dynamic study
(\S\ref{sec:eval_classv}, 70 primary + 30 multi-ecosystem, LF-normalized),
Wilson 95\% reference intervals are \textbf{26.0\% [18.4\%, 35.4\%]} on valid
JSON and \textbf{94.0\% [87.5\%, 97.2\%]} on malformed JSON. Counting repeated
subtype tags across the 277 primary Class~V scripts yields 340 tags (325
\texttt{PreToolUse}, 15 \texttt{PostToolUse}; V-a 119, V-b 108, V-c 76,
V-d 37).

\section{Reference Typed-Hook Policy Example}
\label{app:typed_example}

The following fail-closed Python guard runs under \textsc{SafeHook v2}
\texttt{--mode typed --sandbox}, avoiding shell evaluation entirely and
blocking 12/12 tested shell-metacharacter and destructive-\texttt{rm} flag
variants:
\begin{lstlisting}[language=Python]
#!/usr/bin/env python3
import argparse, os, shlex, sys
METACHARS = (";", "&", "|", "$(", "`", "<", ">", "\n")
p = argparse.ArgumentParser()
p.add_argument("--command", default=None)
args, _ = p.parse_known_args()
if args.command is None:
    sys.stderr.write("Missing --command\n"); sys.exit(2)
try:
    if any(m in args.command for m in METACHARS):
        sys.stderr.write("Compound syntax blocked\n"); sys.exit(2)
    toks = shlex.split(args.command, posix=True) if args.command.strip() else []
    if toks and os.path.basename(toks[0]) == "rm":
        flags = set()
        for t in toks[1:]:
            if t == "--": break
            if t.startswith("--"): flags.add(t)
            elif t.startswith("-") and len(t) > 1: flags.update("-" + c for c in t[1:])
        if (flags & {"-r", "-R", "--recursive"}) and (flags & {"-f", "--force"}):
            sys.stderr.write("Destructive rm blocked\n"); sys.exit(2)
    sys.exit(0)
except Exception as exc:
    sys.stderr.write(f"Guard error: {type(exc).__name__}\n"); sys.exit(2)
\end{lstlisting}

\end{document}